\documentclass[11pt,a4paper]{article}

\usepackage{jheppub}
\usepackage{bm}
\usepackage{verbatim}
\allowdisplaybreaks

\title{The \texorpdfstring{\(\eta\)--\(\eta'\)--\(G\)}{eta-eta'-G} mixing and the pseudoscalar glueball mass in QCD sum rules}

\author[1]{Jia-Hao Liu}
\author[1]{Xing-Gang Wu}
\author[1]{Hai-Jiang Tian}
\author[2]{Dan-Dan Hu}

\affiliation[1]{Department of Physics, Chongqing Key Laboratory for Strongly Coupled Physics, Chongqing University, Chongqing 401331, China}
\affiliation[2]{Department of Physics, Guizhou Minzu University, Guiyang 550025, China}
\emailAdd{liujh@stu.cqu.edu.cn}
\emailAdd{wuxg@cqu.edu.cn}
\emailAdd{tianhaijiang@stu.cqu.edu.cn}
\emailAdd{hudd@stu.cqu.edu.cn}

\abstract{We present an improved determination of the pseudoscalar glueball mass by combining the background-field QCD sum rules with the \(\eta\)--\(\eta^{\prime}\)--\(G\) mixing model. Within the quark-flavor scheme, a single set of operator-product-expansion inputs yields the decay constants \mbox{\(f_{\eta_q}=0.149\pm0.004\)~GeV} and \mbox{\(f_{\eta_s}=0.172\pm0.004\)~GeV}. The flavor ratio is taken as their direct ratio, \(R=1.158^{+0.040}_{-0.038}\), evaluated within one Monte Carlo framework in which the correlated inputs are sampled jointly; the mass-matrix identity compares this ratio in its \((1,3)\) and \((2,3)\) entries, and five matching conditions determine the mass and the remaining unknowns, leaving a residual in the second determination of \(G_q\). A four-ratio cross-check against the KLOE fit outputs, with these decay constants and the complete \(\eta'\to\gamma\gamma\) relation, gives \(\phi_p=(40.95\pm0.73)^\circ\) and \(|\phi_G|=(14.49^{+4.00}_{-5.56})^\circ\). With the original sampling ranges retained for comparison, we obtain \(m_G=1.744^{+0.169}_{-0.118}\)~GeV at the \(1\sigma\) level, together with \(G_q=0.0674^{+0.0072}_{-0.0053}\)~GeV\(^3\), \(G_s=0.0386^{+0.0047}_{-0.0035}\)~GeV\(^3\), \(G_g=0.0464^{+0.0179}_{-0.0144}\)~GeV\(^3\) and \(m_{ss}^2=0.469\pm0.008\)~GeV\(^2\).}

\keywords{QCD sum rules, glueball, \(\eta\)--\(\eta'\) mixing, background field theory}

\begin{document}

\maketitle

\section{Introduction}

Quantum chromodynamics (QCD), the theory of the strong interaction, predicts glueballs~\cite{Fritzsch:1972gl}: bound states built from gluons alone, held together by the non-Abelian self-interaction of the gauge field. The first model of the glueball mass spectrum was given three years later~\cite{Fritzsch:1975pm}. Their experimental discovery, together with the theoretical confirmation that a given state is such a bound state, would furnish a crucial test of the non-Abelian structure of QCD, and the identification of a glueball is therefore one of the central open problems of hadron physics. In practice, the search has remained inconclusive: more than four decades after QCD was established, numerous candidates seen in \(e^+e^-\), \(p\bar p\) and \(\pi N\) collisions have yet to be unambiguously identified. The ambiguity is most visible in the scalar channel (\(0^{++}\)), where lattice QCD places the glueball in the range \(1.3\)--\(2.0\)~GeV. Within that window, \(f_0(1710)\)~\cite{BES:2003iac, BESIII:2013qqz} and \(f_0(1500)\)~\cite{Gray:1983cw, Serpukhov-Brussels-AnnecyLAPP:1983xdr} are the leading candidates, yet both show decay patterns and production rates that sit uneasily with a pure glueball interpretation. The tensor channel (\(2^{++}\)) is no clearer: \(\xi(2230)\)~\cite{MARK-III:1985qfw, BES:1996upd}, once a leading candidate, was not confirmed by later high-statistics data, and the interpretation of \(f_2(2340)\)~\cite{BESIII:2016qzq} is still hampered by the dense overlap of \(f_2\) states.

Among the glueball candidates, the pseudoscalar state with \(J^{PC}=0^{-+}\) has attracted particular attention for its distinctive production and decay properties, although neither its identification nor its mass is settled. Lattice QCD (LQCD) places it in the range \(2.3\)--\(3.0\)~GeV, with the quenched determinations clustering at \(2.3\)--\(2.6\)~GeV and the much smaller number of simulations with dynamical quarks landing in the same window~\cite{Morningstar:1997ff, Morningstar:1999rf, Chen:2005mg, Richards:2010ck, Gregory:2012hu, Chowdhury:2014mra, Sun:2017ipk, Gao:2024nzg}. Since such a state mixes with quark--antiquark mesons of the same quantum numbers, the isospin-singlet pseudoscalars \(\eta(547)\), \(\eta^{\prime}(958)\), \(\eta(1295)\), \(\eta(1405)\), \(\eta(1475)\), \(\eta(1760)\) and \(\eta(2225)\) are all potential partners. The most promising candidate is \(X(2370)\), observed by the BESIII Collaboration in \(J/\psi\) radiative decays~\cite{BESIII:2010gmv}: its mass and its production and decay properties~\cite{BESIII:2019wkp} are those expected of a pseudoscalar glueball, and its spin-parity has since been established as \(0^{-+}\)~\cite{BESIII:2023wfi}. The Collaboration has carried its case further, concluding that the lightest \(0^{-+}\) glueball is the dominant constituent of \(X(2370)\)~\cite{BESIII:2026mvn}. Whether \(X(2370)\) is the lightest \(0^{-+}\) glueball or its first radial excitation nonetheless remains open. A recent study reaches a different conclusion, finding the arguments advanced for a glueball-dominated \(X(2370)\) to be flawed and all of its observed properties to be accounted for naturally by a \(\bar\Sigma\Sigma\)-molecule-dominated state~\cite{Ben:2026afy}. Another recent reanalysis of the same \(J/\psi\) radiative decays also argues that ``\(X(2370)\) is not exceptional compared with the other reported pseudoscalar states in this mass region. Therefore, interpreting \(X(2370)\) as a glueball-dominated state should be treated with caution''~\cite{Peng:2026yol}. The constituent structure of the same state has also been examined along a separate line, in which a flavor-singlet hybrid, a compact tetraquark and a trigluon glueball all reproduce the observed three-pseudoscalar decay patterns, with the hybrid giving the best description and two decay ratios proposed to tell the three apart~\cite{Zhang:2026dec}. That line of work fixes what the state is made of; the question addressed below is where its mass lies.

In all of these treatments the mass comes either from first principles or from the observed levels---LQCD computing the glueball spectrum directly, the phenomenological analyses fitting the levels---and in neither case does the mixing itself supply it. The QCD sum rules (QCDSR), applied to the \(\eta\)--\(\eta^{\prime}\) system, supply instead the inputs that the mixing relation needs: from a single set of operator-product-expansion (OPE) inputs they give the flavor decay constants, the anomaly elements then following from matching, so that the glueball mass is read off the mixing relation rather than fitted to the data. Which inputs are required depends on the way the mixing is parametrized. Two mixing conventions are in common use, the quark-flavor (QF) scheme, which rests on flavor decomposition, and the singlet--octet (SO) scheme of chiral perturbation theory~\cite{Nasrallah:2004ms, Liu:2012ib, Agaev:2015faa}; both are set out in Sec.~\ref{sec:2}. The inversion must then be carried out in a scheme that contains the glueball, and the \(\eta\)--\(\eta^{\prime}\)--\(G\) system is the minimal such scheme. There is a concrete discrepancy to confront: earlier treatments of this mixing, e.g.\ Refs.~\cite{Zhang:2025yeu, Cheng:2008ss}, returned \(m_G\sim 1.5\)~GeV, well below the BESIII mass of \(X(2370)\). As noted in Ref.~\cite{Zhang:2025yeu}, the inverted mass grows with \(f_{\eta_q}\) and falls with \(f_{\eta_s}\), and much of the discrepancy can be traced to the two decay constants, which in that work came from separate determinations resting on different inputs and procedures. Section~\ref{sec:offdiag} shows that a possible charm component in the \(\eta\) and \(\eta^{\prime}\) mesons cannot close the gap: the charmonium level lies above the glueball, so that its admixture acts as a second-order and strictly downward repulsion, of order a MeV at the mixing angle the data allow. We therefore recompute both constants in a single QCDSR calculation, with one set of inputs and a consistent treatment of the Borel windows, and then re-derive the glueball mass within the \(\eta\)--\(\eta^{\prime}\)--\(G\) scheme.

The paper is organized as follows. Section~\ref{sec:2} sets out the framework, namely the \(\eta\)--\(\eta^{\prime}\)--\(G\) mixing formalism and the determination of \(f_{\eta_q}\) and \(f_{\eta_s}\) from the background-field QCD sum rules (BFTSR). Section~\ref{sec:3} presents the numerical analysis, Section~\ref{sec:discussion} confronts the inverted mass with earlier determinations, quantifies what the remaining inputs can and cannot supply, and turns the anomaly elements into a radiative-production prediction; Section~\ref{sec:summary} summarizes the findings and the directions in which the analysis can be improved. Appendix~\ref{app:phiP} collects the inputs and pulls of the mixing-angle fit, and Appendix~\ref{app:radiative} sets out how the anomaly elements are turned into the radiative-production ratio, \({\Gamma(J/\psi\to\gamma G)}/{\Gamma(J/\psi\to\gamma\eta')}\).

\section{Theoretical framework and QCD sum rule formalism}\label{sec:2}

\subsection{The \texorpdfstring{\(\eta\)--\(\eta'\)--\(G\)}{eta-eta'-G} mixing mechanism}\label{sec:2A}

For the \(\eta\)--\(\eta'\)--\(G\) mixing, we adopt the scheme of Ref.~\cite{Cheng:2008ss}; its main ingredients are summarized here, so that the notation used below is self-contained.

The mixing is parametrized in the basis formed by the quark--antiquark and gluon states,
\begin{equation}
|\eta_q\rangle=\frac{1}{\sqrt2}\big(|u\bar u\rangle+|d\bar d\rangle\big),\qquad
|\eta_s\rangle=|s\bar s\rangle,\qquad |g\rangle=|gg\rangle,
\label{eq:flavor-states}
\end{equation}
whose \(SU(3)\) singlet and octet combinations are
\begin{equation}
\begin{aligned}
|\eta_1\rangle&=\sin\theta_i\,|\eta_q\rangle+\cos\theta_i\,|\eta_s\rangle,\\
|\eta_8\rangle&=\cos\theta_i\,|\eta_q\rangle-\sin\theta_i\,|\eta_s\rangle,
\end{aligned}
\label{eq:singlet-octet}
\end{equation}
with the ideal mixing angle \(\theta_i\simeq54.7^\circ\)~\cite{Feldmann:1998vh}. The normalization of \(|\eta_q\rangle\) is that of the combination of the \(u\) and \(d\) axial-vector currents introduced below, \(J^{q}_{\mu5}\).

Since the unmixed glueball \(|g\rangle\) is assumed to mix only with the flavor singlet \(|\eta_1\rangle\) and not with the octet, we work in the SO scheme and pass to the QF basis through the ideal mixing angle. The physical states then follow from the flavor states through the product of three rotations,
\begin{equation}
    \begin{pmatrix}|\eta\rangle\\[2pt]|\eta'\rangle\\[2pt]|G\rangle\end{pmatrix}
    = U_3(\theta)\,U_1(\phi_G)\,U_3(\theta_i)
    \begin{pmatrix}|\eta_q\rangle\\[2pt]|\eta_s\rangle\\[2pt]|g\rangle\end{pmatrix},
    \label{eq:full-transform}
\end{equation}
where, reading from right to left, \(U_3(\theta_i)\) rotates the QF basis into the SO basis, \(U_1(\phi_G)\) mixes the flavor singlet \(|\eta_1\rangle\) with the unmixed glueball \(|g\rangle\), and \(U_3(\theta)\) mixes the octet \(|\eta_8\rangle\) with the resulting singlet--glueball combination. The two elementary rotations are
\begin{align}
    U_3(\alpha)&=\begin{pmatrix}
        \cos\alpha & -\sin\alpha & 0\\
        \sin\alpha & \cos\alpha & 0\\
        0 & 0 & 1
    \end{pmatrix},
    \qquad
    U_1(\phi_G)=\begin{pmatrix}
        1 & 0 & 0\\
        0 & \cos\phi_G & \sin\phi_G\\
        0 & -\sin\phi_G & \cos\phi_G
    \end{pmatrix},
    \label{eq:rotations}
\end{align}
Both rotations are orthogonal, \(U_3^{\mathsf T}(\alpha)=U_3(-\alpha)=U_3^{-1}(\alpha)\) and likewise for \(U_1\); their product, taken in the order written, is the full mixing matrix,
\begin{equation}
    \begin{aligned}[c]
        &U(\theta,\phi_G,\theta_i)=U_3(\theta)\,U_1(\phi_G)\,U_3(\theta_i)\\
        &\quad=
        \begin{pmatrix}
            \cos\theta\cos\theta_i-\sin\theta\sin\theta_i\cos\phi_G
            & -\sin\theta\cos\theta_i\cos\phi_G-\cos\theta\sin\theta_i
            & -\sin\theta\sin\phi_G\\[2pt]
            \cos\theta\sin\theta_i\cos\phi_G+\sin\theta\cos\theta_i
            & \cos\theta\cos\theta_i\cos\phi_G-\sin\theta\sin\theta_i
            & \cos\theta\sin\phi_G\\[2pt]
            -\sin\theta_i\sin\phi_G
            & -\cos\theta_i\sin\phi_G
            & \cos\phi_G
        \end{pmatrix}.
    \end{aligned}
    \label{eq:u-matrix}
\end{equation}

The three angles entering \(U\) are defined as follows. \(\theta\) is the SO mixing angle, the angle of the rotation that mixes the octet with the singlet--glueball combination; it is related to the QF angle \(\phi_p\) by
\begin{equation}
\theta=\phi_p-\theta_i,
\label{eq:theta-phi}
\end{equation}
with \(\theta_i\) the ideal mixing angle introduced above, \(\cos\theta_i=\sqrt{1/3}\)~\cite{Feldmann:1998vh}. \(\phi_G\) is the mixing angle between the flavor singlet \(|\eta_1\rangle\) and the unmixed glueball \(|g\rangle\), whose sine measures the gluonium admixture, \(Z_G\equiv\sin\phi_G\), so that \(Z_G^2=\sin^2\phi_G\) is the gluonium fraction carried by the \(\eta'\) in the limit \(\theta\to0\). The matrix \(U\) is orthogonal for any values of the three angles, so that Eq.~(\ref{eq:full-transform}) can be inverted by transposition.

The decay constants of the flavor states are defined through the matrix elements of the axial-vector currents,
\begin{align}
    \langle 0|\bar q\gamma^\mu\gamma_5 q|\eta_q(P)\rangle
    &=\frac{i}{\sqrt2}f_{\eta_q}P^\mu, \quad q=u,d, \\
    \langle 0|\bar s\gamma^\mu\gamma_5 s|\eta_s(P)\rangle
    &=i\,f_{\eta_s}P^\mu, \label{eq:dc-def}
\end{align}
and the cross and glueball decay constants \(f^{q}_{\eta_s}\), \(f^{s}_{\eta_q}\), \(f^{q}_g\), \(f^{s}_g\) are defined analogously. Owing to the mixing structure of Eq.~(\ref{eq:full-transform}), the decay constants of the physical states follow the same pattern,
\begin{equation}
    \begin{pmatrix}
        f^{q}_{\eta} & f^{s}_{\eta}\\[2pt]
        f^{q}_{\eta'} & f^{s}_{\eta'}\\[2pt]
        f^{q}_G & f^{s}_G
    \end{pmatrix}
    =U(\theta,\phi_G,\theta_i)
    \begin{pmatrix}
        f_{\eta_q} & f^{s}_{\eta_q}\\[2pt]
        f^{q}_{\eta_s} & f_{\eta_s}\\[2pt]
        f^{q}_g & f^{s}_g
    \end{pmatrix}.
    \label{eq:dc-physical}
\end{equation}
The connection to the meson masses is established through the anomalous Ward identity. With the flavor currents of Feldmann, Kroll and Stech (FKS)~\cite{Feldmann:1998vh}, \(J^{q}_{\mu5}\equiv(\bar u\gamma_\mu\gamma_5 u +\bar d\gamma_\mu\gamma_5 d)/\sqrt2\) and \(J^{s}_{\mu5}\equiv\bar s\gamma_\mu\gamma_5 s\),
\begin{align}
    \partial^\mu J^{q}_{\mu5}
    &=\sqrt2\,i\,(m_u\bar u\gamma_5 u+m_d\bar d\gamma_5 d)
    +\sqrt2\,\frac{\alpha_s}{4\pi}G_{\mu\nu}\tilde G^{\mu\nu}, \nonumber \\
    \partial^\mu J^{s}_{\mu5}
    &=2i\,m_s\bar s\gamma_5 s
    +\frac{\alpha_s}{4\pi}G_{\mu\nu}\tilde G^{\mu\nu}, \nonumber
\end{align}
and sandwiching these between the vacuum and a physical pseudoscalar state \(|P\rangle\) (\(P=\eta,\eta^{\prime},G\)) yields
\begin{equation}
\langle 0|\partial^\mu J^{q,s}_{\mu5}|P\rangle=m_P^2\,f^{q,s}_P,
\end{equation}
which ties the mass matrix to the decay constants. Following the anomalous-Ward-identity derivation of Ref.~\cite{Cheng:2008ss}, the mass matrix in the flavor basis \((\eta_q,\eta_s,g)\) reads
\begin{equation}
    \mathcal{M}_{qsg}
    =U^\dagger(\theta,\phi_G,\theta_i)\,M^2\,U(\theta,\phi_G,\theta_i)\,\tilde J,
    \label{eq:mass-matrix}
\end{equation}
with
\begin{equation}
    \mathcal{M}_{qsg}
    =\begin{pmatrix}
        m^2_{qq}+\frac{\sqrt2}{f_{\eta_q}}G_q
        & m^2_{sq}+\frac{1}{f_{\eta_s}}G_q & 0\\[4pt]
        m^2_{qs}+\frac{\sqrt2}{f_{\eta_q}}G_s
        & m^2_{ss}+\frac{1}{f_{\eta_s}}G_s & 0\\[4pt]
        m^2_{qg}+\frac{\sqrt2}{f_{\eta_q}}G_g
        & m^2_{sg}+\frac{1}{f_{\eta_s}}G_g & 0
    \end{pmatrix},
\end{equation}
\begin{equation}
    M^2=\mathrm{diag}(m^2_\eta,m^2_{\eta'},m^2_G),
    \label{eq:mass-matrix-elements}
\end{equation}
\begin{equation}
    \tilde J=\begin{pmatrix}
        1 & \frac{f^{s}_{\eta_q}}{f_{\eta_s}} & 0\\[4pt]
        \frac{f^{q}_{\eta_s}}{f_{\eta_q}} & 1 & 0\\[4pt]
        \frac{f^{q}_g}{f_{\eta_q}} & \frac{f^{s}_g}{f_{\eta_s}} & 0
    \end{pmatrix},
    \label{eq:Jtilde}
\end{equation}
where \(\tilde J\) encodes the decay-constant ratios that arise from the non-orthogonality of the flavor currents, and
\begin{equation}
    m^2_{qq,qs,qg}=\frac{\sqrt2}{f_{\eta_q}}
    \langle 0|m_u\bar u i\gamma_5 u+m_d\bar d i\gamma_5 d|\eta_q,\eta_s,g\rangle,
\end{equation}
\begin{equation}
    m^2_{sq,ss,sg}=\frac{2}{f_{\eta_s}}
    \langle 0|m_s\bar s i\gamma_5 s|\eta_q,\eta_s,g\rangle,
    \label{eq:pseudo-defs}
\end{equation}
\begin{equation}
    G_{q,s,g} =\langle 0|\tfrac{\alpha_s}{4\pi}G\tilde G|\eta_q, \eta_s, g\rangle.
    \label{eq:anomaly-defs}
\end{equation}
The third column of \(\tilde J\) vanishes because there are only two axial-vector currents and no gluon analogue of them. In the approximation adopted below, the cross decay constants are dropped and \(\tilde J\) reduces to the unit matrix on the flavor block, so that, apart from the vanishing third column, the mass matrix of Eq.~(\ref{eq:mass-matrix}) reduces to the matrix \(A\) defined in Eq.~(\ref{eq:A-def}), which is the one constrained by the matching conditions of Sec.~\ref{sec:glueball-mass}. The ratios collected in \(\tilde J\) are the cross decay constants; in the large-\(N_c\) limit~\cite{tHooft:1973alw, Witten:1979kg, Veneziano:1979ec, Feldmann:1998vh, Cheng:2008ss} they are of order \(1/\sqrt{N_c}\), as used in the counting of Sec.~\ref{sec:offdiag}. Owing to the OZI rule, both the off-diagonal density-matrix elements and the cross decay constants are set to zero in the baseline inversion, whereas the sizable anomaly elements \(G_q\), \(G_s\) and \(G_g\) are retained~\cite{Cheng:2008ss}. The explicit mass-matrix elements in terms of the physical masses and mixing angles, given in the appendix of Ref.~\cite{Zhang:2025yeu}, are then used directly below.

With \(f_{\eta_q}\), \(f_{\eta_s}\) and the anomaly elements at hand, \(m_G\) follows from the mass matrix, Eq.~(\ref{eq:mass-matrix}), through the matching condition imposed on the two entries of
\begin{equation}
A\equiv U^\dagger M^2U,
\label{eq:A-def}
\end{equation}
whose \((1,3)\) and \((2,3)\) entries read
\begin{align}
A_{13}&=\sin\phi_G\Big[m_\eta^2\sin\theta(\sin\theta\sin\theta_i\cos\phi_G-\cos\theta\cos\theta_i)\notag\\
&\qquad+m_{\eta^\prime}^2\cos\theta(\cos\theta\sin\theta_i\cos\phi_G+\sin\theta\cos\theta_i)
-m_G^2\sin\theta_i\cos\phi_G\Big], \label{eq:A13}\\[7pt]
A_{23}&=\sin\phi_G\Big[m_\eta^2\sin\theta(\sin\theta\cos\theta_i\cos\phi_G+\cos\theta\sin\theta_i)\notag\\
&\qquad+m_{\eta^\prime}^2\cos\theta(\cos\theta\cos\theta_i\cos\phi_G-\sin\theta\sin\theta_i)
-m_G^2\cos\theta_i\cos\phi_G\Big]. \label{eq:A23}
\end{align}
The matching condition is that these two entries stand in the ratio fixed by the
decay constants,
\begin{equation}
\frac{A_{13}}{A_{23}}=\frac{\sqrt{2}f_{\eta_s}}{f_{\eta_q}}=\sqrt2\,R,
\label{eq:glueball-mass-relation}
\end{equation}
which, after cross-multiplication, is linear in \(m_G^2\) and therefore determines the glueball mass. In practice, it is helpful to introduce the flavor ratio
\begin{equation}
	R \equiv \frac{f_{\eta_s}}{f_{\eta_q}}, \label{eq:R-definition}
\end{equation}
which is the only combination of the two decay constants that enters the mass inversion at fixed angles in this truncation. Since both constants are reconstructed from the same OPE inputs, a common shift of the shared condensates moves them in the same direction, and the common-mode part cancels in the quotient; the residual correlation between the two channels is quantified in Sec.~\ref{sec:R-direct}, where it changes the variance by a few percent.

The role that \(R\) plays in the inversion fixes the choice made below. Eq.~(\ref{eq:glueball-mass-relation}) equates the ratio \(A_{13}/A_{23}\) with \(\sqrt2R\), and \(m_G\) follows from solving that relation for \(m_G^2\). Because the relation is linear in \(m_G^2\), it holds identically for whatever value is assigned to \(R\): the inversion fixes \(m_G^2\) so that the two entries come out in the ratio \(\sqrt2R\), and so tests nothing about \(R\) itself. If \(R\) is the ratio of the decay constants of the flavor states, this is precisely the statement that the anomaly element \(G_g\) extracted from the two rows coincides, as it must for a single glueball. We therefore take \(R\) to be the direct ratio \(f_{\eta_s}/f_{\eta_q}\), evaluated inside a Monte Carlo in which the shared inputs are sampled jointly.

\subsection{Decay constants from background-field QCD sum rules}
\label{sec:2B}

A basic assumption of QCDSR is the existence of nonvanishing vacuum condensates~\cite{Shifman:1978bx}, which are organized systematically in the background-field approach~\cite{Ambjorn:1982bp, Hubschmid:1982pa, Govaerts:1983ka, Novikov:1984ecy, Govaerts:1984bk, Huang:1989gv}. In this approach the quark and gluon fields are split into background fields and quantum fluctuations, the nonperturbative effects residing in the vacuum expectation values of the former and the perturbative ones in the latter. Taking the background-field theory as the theoretical basis of QCDSR then has two advantages: it offers a distinct physical picture, and it greatly simplifies the calculation, since the quantum fluctuations and the background fields can be assigned different gauge conditions.

We adopt this BFTSR method~\cite{Huang:1989gv} for \(f_{\eta_q}\) and \(f_{\eta_s}\), and restrict ourselves to the zeroth-order sum rules of the two channels; the higher moments of their leading-twist light-cone distribution amplitudes (LCDAs) are not needed here. The explicit expressions, taken from Refs.~\cite{Hu:2023pdl, Zhang:2025yeu}, are used below.

The sum rule for \(f_{\eta_q}\) reads
\begin{align}
\frac{f^2_{\eta_q}}{M^2 e^{\tilde m^2_{\eta_q}/M^2}}
&=\frac{1}{4\pi^2}\Big(1+\frac{\alpha_s}{\pi}A'_1\Big)
\Big(1-e^{-s_0^{\eta_q}/M^2}\Big)
+\frac{(m_u+m_d)\langle\bar{q}q\rangle}{M^4} \notag \\[3pt]
&\quad-\frac{(m_u+m_d)\langle g_s\bar{q}\sigma TGq\rangle}{18M^6}
+\frac{\langle\alpha_sG^2\rangle}{12\pi M^4}
+\frac{4\langle g_s \bar{q}q \rangle^2}{18M^6} \notag \\[3pt]
&\quad+\frac{(2+\kappa^2)}{486\pi^2}\frac{\langle g_s^2 \bar{q}q\rangle^2}{M^6}
\Big[-50\Big(-\ln\frac{M^2}{\mu_0^2}\Big)+105\Big],
\label{eq:sumrule-fetaq}
\end{align}
where the parameter \(\kappa=\langle\bar{s}s\rangle/\langle\bar{q}q\rangle\) follows from the relation \(\sum_{\psi=u,d,s}\langle g_s^2\bar{\psi}\psi\rangle^2=(2+\kappa^2)\langle g_s^2\bar{q}q\rangle^2\)~\cite{Shifman:1978bx}, obtained in the operator-product expansion~\cite{Wilson:1969zs}. The free-quark-loop perturbative term in each channel carries the one-loop radiative factor \(1+(\alpha_s/\pi)A'_1\), with \(A'_1\) the one-loop spectral coefficient; we adopt the approximate estimate \(A'_1=1\) from the quark--antiquark QCDSR analysis of Ref.~\cite{Colangelo:2000dp} and retain the same factor in both the \(\eta_q\) and \(\eta_s\) channels. The coefficient itself is not known beyond that estimate: with \(\delta A'_1=\pm0.2\), the factor \(1+(\alpha_s/\pi)A'_1\) varies by \(\pm2\%\) at \(\mu\simeq1.1~\mathrm{GeV}\), where \(\alpha_s\simeq0.34\), and the decay constants by about \(\pm1\%\), the perturbative term dominating the right-hand side of Eqs.~(\ref{eq:sumrule-fetaq}) and~(\ref{eq:sumrule-fetas}). Added in quadrature, it shifts the \(\pm0.004~\mathrm{GeV}\) errors quoted below by less than \(0.001~\mathrm{GeV}\); being common to the two channels, it also cancels in the ratio \(R\), which differs between them only through \(\alpha_s(M^2)\), falling by \(0.02\) from one window to the other, so that the residual displacement of \(m_G\) stays at the \(0.01~\mathrm{GeV}\) level. The scale dependence of \(\alpha_s\), of the quark masses and of the condensates is accounted for by their one-loop renormalization-group evolution.

The sum rule for \(f_{\eta_s}\) reads
\begin{align}
\frac{f_{\eta_s}^2}{M^2 e^{\tilde m^2_{\eta_s}/M^2}}
&=\frac{1}{\pi M^2}\int_{4m_s^2}^{s_0^{\eta_s}}ds\, e^{-s/M^2}
\Big(1+\frac{\alpha_s}{\pi}A'_1\Big)\frac{v(3-v^2)}{8\pi}
+\frac{2m_s\langle\bar{s}s\rangle}{M^4} \notag \\[3pt]
&\quad+\frac{\langle\alpha_s G^2 \rangle}{12\pi M^4}
-\frac{m_s\langle g_s\bar{s}\sigma TGs\rangle}{9M^6}
+\frac{4\langle g_s\bar{s}s\rangle^2}{81M^6} \notag \\[3pt]
&\quad+\frac{(2+\kappa^2)\langle g_s^2 \bar{q}q\rangle^2}{486\pi^2 M^6}
\biggl\{-50\biggl(-\ln\frac{M^2}{\mu_0^2}\biggr)+105\biggr\} \notag \\[3pt]
&\quad+m_s^2\biggl[\frac{\langle\alpha_s G^2\rangle}{3\pi M^6}
-\frac{\langle g_s^3 f G^3\rangle}{72\pi^2 M^8} -\frac{(2+\kappa^2)\langle g_s^2 \bar{q}q\rangle^2}{972\pi^2M^8}\biggl\{8\biggl(-\ln\frac{M^2}{\mu_0^2}\biggr)+132\biggr\} \notag \\[3pt]
&\qquad\qquad-\frac{4}{3}\frac{m_s\langle\bar{s}s\rangle}{M^6}
-\frac{m_s\langle g_s\bar{s}\sigma TGs\rangle}{3M^8}
-\frac{4}{81}\frac{\langle g_s \bar{s}s\rangle^2}{M^8}\biggr],
\label{eq:sumrule-fetas}
\end{align}
where \(v^2=1-4m_s^2/s\).

The masses entering the exponentials of Eqs.~(\ref{eq:sumrule-fetaq}) and~(\ref{eq:sumrule-fetas}) are the effective pseudoscalar masses \(\tilde m_{\eta_q}\) and \(\tilde m_{\eta_s}\). In the strange channel, the omitted quark-mass-dependent one-loop perturbative term enters only at \(\mathcal{O}(\alpha_s m_s^2/s)\) and is negligible at the present accuracy; any remaining higher-order correction is absorbed into the higher-order uncertainty. The zeroth-order moment is set to unity, as required by the standard normalization of the leading-twist light-cone distribution amplitudes, \(\langle\xi^0_{2;\eta_j}\rangle=1\), i.e.\ \(\int_0^1dx\,\phi_{2;\eta_j}(x)=1\) for \(j=q,s\); the normalization enters the sum rule directly, and no separate numerical moment cut is applied.

Two parameters control each of these QCDSR, the continuum threshold \(s_0\) and the Borel parameter \(M^2\). The threshold is fixed by quark-hadron duality, \(\sqrt{s_0}\) lying in the duality gap between the mass of the highest resonance retained in the pole term and that of the first radial excitation; the Borel window, and the criteria that define it in each channel, are specified in Sec.~\ref{sec:fdecays}. In the numerical analysis that follows, these two sum rules are the only correlator input: the decay constants are evaluated channel by channel in their own Borel windows, and the flavor ratio \(R\) is formed as their quotient within a single Monte Carlo in which every uncertain input is sampled once. \(R\), together with the mixing angles, then fixes the right-hand side of Eq.~(\ref{eq:glueball-mass-relation}), from which the inversion returns the pseudoscalar glueball mass.

\section{Numerical analysis} \label{sec:3}

\subsection{Input parameters} \label{inputs}

The inputs used in the numerical analysis are as follows. According to the Particle Data Group (PDG)~\cite{ParticleDataGroup:2026}, the quark masses at \(\mu=2\)~GeV are \(m_s=0.0929\pm0.0007\)~GeV, \(m_u=2.16\pm0.07\)~MeV and \(m_d=4.70\pm0.07\)~MeV, while the \(\eta\) and \(\eta'\) masses read \(m_\eta=0.5479\)~GeV and \(m_{\eta'}=0.9578\)~GeV. We also need the nonperturbative vacuum condensates up to dimension six: the quark condensate \(\langle\bar{q}q\rangle\), the quark-gluon condensate \(\langle g_s\bar{q}\sigma TGq\rangle\), the four-quark condensates \(\langle g_s\bar{q}q\rangle^2\), \(\langle g_s^2\bar{q}q\rangle^2\) and the strange-quark analogue \(\langle g_s\bar{s}s\rangle^2\), the gluon condensate \(\langle\alpha_sG^2\rangle\), and the triple-gluon condensate \(\langle g_s^3fG^3\rangle\). Their values are taken from Refs.~\cite{Colangelo:2000dp, Narison:2014wqa, Narison:2014ska}:
\begin{align}
	\langle\bar{q}q\rangle &= (-2.417^{+0.227}_{-0.114})\times 10^{-2} \,\mathrm{GeV}^3, \notag \\[2pt]
	\langle g_s \bar{q}q\rangle^2 &= (2.082^{+0.743}_{-0.697})\times 10^{-3} \,\mathrm{GeV}^6, \notag \\[2pt]
	\langle g_s^2 \bar{q}q \rangle^2 &= (7.420^{+2.614}_{-2.483})\times 10^{-3} \,\mathrm{GeV}^6, \notag \\[2pt]
	\langle \alpha_s G^2 \rangle &= 0.038\pm0.011 \,\mathrm{GeV}^4, \notag \\[2pt]
	\langle g_s^3 fG^3\rangle &\approx 0.045 \,\mathrm{GeV}^6, \notag \\[2pt]
	\langle g_s\bar{s}s \rangle^2 &=(1.541^{+0.543}_{-0.516})\times 10^{-3} \,\mathrm{GeV}^6.
\end{align}
Following the standard convention, the mixed quark-gluon condensates read \(\langle g_s\bar{q}\sigma TGq\rangle=m_0^2\langle\bar{q}q\rangle\) with \(m_0^2=0.80\pm0.02\)~GeV\(^2\), and \(\langle g_s\bar{s}\sigma TGs\rangle=m_0^2\langle\bar{s}s\rangle=m_0^2\kappa\langle\bar{q}q\rangle\) with \(\kappa=\langle\bar{s}s\rangle/\langle\bar{q}q\rangle=0.74\pm0.03\)~\cite{Narison:2014wqa}. Propagating these in quadrature gives
\begin{align}
	\langle g_s \bar{q} \sigma TGq\rangle &= (-1.934^{+0.188}_{-0.103})\times 10^{-2} \,\mathrm{GeV}^5, \notag \\[2pt]
	\langle g_s \bar{s} \sigma TGs\rangle &= (-1.431^{+0.151}_{-0.096})\times 10^{-2} \,\mathrm{GeV}^5.
\end{align}
The four-quark combination \(\sum_{\psi=u,d,s}\langle g_s^2\bar{\psi}\psi\rangle^2=(2+\kappa^2)\langle g_s^2\bar{q}q\rangle^2\) then yields
\begin{equation}
	\sum_{\psi}\langle g_s^2 \bar{\psi}\psi\rangle^2=(1.891^{+0.665}_{-0.633})\times 10^{-2} \,\mathrm{GeV}^6.
\end{equation}
The remaining basic inputs are the effective pseudoscalar masses \(\tilde m_{\eta_q}=0.370\)~GeV~\cite{Bali:2015eta} and \(\tilde m_{\eta_s}=0.6885\)~GeV~\cite{Dowdall:2013vus}, the reference scale \(\mu_{\rm ref}=2\)~GeV at which the condensates are quoted, and the scale \(\mu_0=1\)~GeV that enters the logarithms of the OPE.

The running coupling is evaluated at one loop; for \(N_f\) active flavors, the solution of its renormalization-group equation (RGE) reads
\begin{equation}
\alpha_s(\mu)=\frac{4\pi}{\beta_0(N_f)\,\ln\left(\mu^2/\Lambda_{N_f}^2\right)}, \qquad
\beta_0(N_f)=11-\frac{2}{3}N_f,
\label{eq:alpha-rge}
\end{equation}
where \(\Lambda_{N_f}\) is the QCD scale in the \(N_f\)-flavor sector. We anchor the running to the PDG world average \(\alpha_s(M_Z)=0.1180\) at \(M_Z=91.1876\)~GeV~\cite{ParticleDataGroup:2026}, which fixes \(\Lambda_5=0.0878\)~GeV; matching the coupling continuously at the \(b\)- and \(c\)-quark thresholds, \(m_b=4.186\)~GeV and \(m_c=1.2729\)~GeV, then gives \(\Lambda_4=0.1196\)~GeV and \(\Lambda_3=0.1425\)~GeV. The running scale is \(\mu=\sqrt{M^2}\), which varies with the Borel parameter; the logarithms of the OPE, by contrast, are evaluated at the fixed scale \(\mu_0=1~\mathrm{GeV}\), at which the decay constants are quoted.

The current quark masses, the quark condensate, the four-quark condensate \(\langle g_s\bar{q}q\rangle^2\) and the parameter \(m_0^2\) are evolved from the reference scale \(\mu_{\rm ref}=2\)~GeV to the running scale \(\mu\) through the one-loop RGEs~\cite{Yang:1993bp, Hwang:1994vp, Lu:2006fr, Zhong:2021epq},
\begin{align}
m(\mu)&=m(\mu_{\rm ref})\left[\frac{\alpha_s(\mu)}{\alpha_s(\mu_{\rm ref})}\right]^{4/b},\\
\langle\bar{q}q\rangle(\mu)&=\langle\bar{q}q\rangle(\mu_{\rm ref})
\left[\frac{\alpha_s(\mu)}{\alpha_s(\mu_{\rm ref})}\right]^{-4/b},\\
\langle g_s\bar{q}q\rangle^2(\mu)&=\langle g_s\bar{q}q\rangle^2(\mu_{\rm ref})
\left[\frac{\alpha_s(\mu)}{\alpha_s(\mu_{\rm ref})}\right]^{-4/b},\\
m_0^2(\mu)&=m_0^2(\mu_{\rm ref})
\left[\frac{\alpha_s(\mu)}{\alpha_s(\mu_{\rm ref})}\right]^{+14/(3b)},
\end{align}
with \(b\equiv\beta_0=(33-2N_f)/3\), which equals 9 for \(N_f=3\). The gluon, triple-gluon, and \(\langle g_s^2\bar{q}q\rangle^2\) condensates are held fixed. The coupling is run piecewise across the charm threshold, whereas the exponents in these RGEs are evaluated with \(N_f=3\), i.e.\ \(b=9\). The strange input \(\langle g_s\bar s s\rangle^2\) is fixed while its light counterpart runs, as in the standard two-point QCDSR treatment~\cite{Shifman:1978bx, Reinders:1984sr}.

\subsection{The flavor decay constants \texorpdfstring{\(f_{\eta_q}\)}{f\_etaq} and \texorpdfstring{\(f_{\eta_s}\)}{f\_etas}}
\label{sec:fdecays}

The two decay constants are computed separately from the sum rules of Eqs.~(\ref{eq:sumrule-fetaq}) and~(\ref{eq:sumrule-fetas}), with one set of OPE inputs but a continuum threshold and a Borel window of its own in each channel. In the \(\eta_q\) channel the highest state retained in the pole term is the \(\eta'(958)\), with \(m_{\eta'}^2=0.917~\mathrm{GeV}^2\), and the threshold is usually taken just above it, \(s_0^{\eta_q}=(0.95\pm0.10)~\mathrm{GeV}^2\)~\cite{Hu:2023pdl}, i.e.\ \(\sqrt{s_0^{\eta_q}}=0.97~\mathrm{GeV}\). The strange channel retains the same state, its threshold being set by the requirement that the Borel plateau of \(f_{\eta_s}(M^2)\) stay flat within the truncation error: \(s_0^{\eta_s}=(1.30\pm0.10)~\mathrm{GeV}^2\), i.e.\ \(\sqrt{s_0^{\eta_s}}=1.14~\mathrm{GeV}\), below the first strange pseudoscalar radial, which lies at \(1.4\)--\(1.5~\mathrm{GeV}\)~\cite{ParticleDataGroup:2026}. Both thresholds therefore sit inside the duality gap of Sec.~\ref{sec:2B}, between the retained resonance and the first radial excitation. A band of \(\pm0.10~\mathrm{GeV}^2\) is propagated on each threshold as a theoretical uncertainty; Sec.~\ref{sec:sensitivity} shows that these two bands, rather than the condensates, dominate the error on \(m_G\).

The Borel parameter is an auxiliary input and has no physical meaning; consequently, the result should not depend on it. This is achieved by finding a ``stability window'' (the Borel window), i.e.\ an interval in which the outcome of the QCD sum rule is almost independent of \(M^2\). In order to determine this window in each channel, we adopt the following criteria, the dimension-six bound being tightened in the strange channel:
\begin{itemize}
	\item the continuum contribution is less than 30\% in both channels;
	\item the contribution of the dimension-six condensates is no more than 5\% in the \(\eta_q\) channel and 0.5\% in the \(\eta_s\) one;
	\item the value of \(f_{\eta_q}\) or \(f_{\eta_s}\) is stable inside its Borel window.
\end{itemize}

\begin{figure}[htb]
	\begin{center}
		\begin{minipage}[t]{0.495\textwidth}
			\centering
			\includegraphics[width=\linewidth]{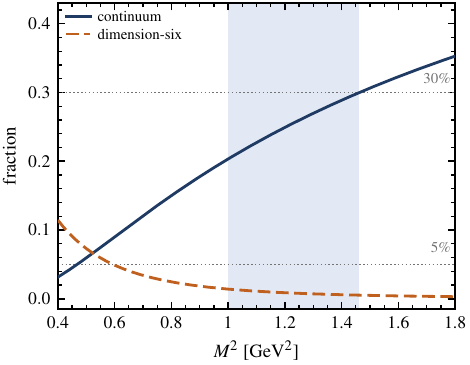}\\[1pt]{\small(a)}
		\end{minipage}\hfill
		\begin{minipage}[t]{0.495\textwidth}
			\centering
			\includegraphics[width=\linewidth]{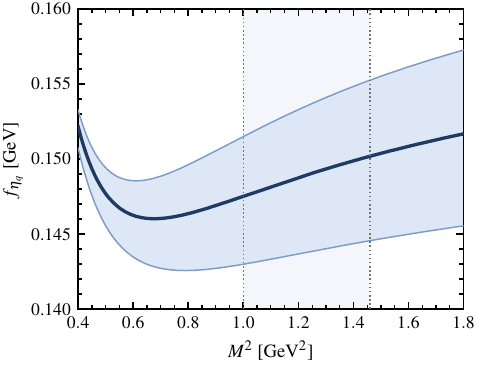}\\[1pt]{\small(b)}
		\end{minipage}
	\end{center}
	\caption{Borel-window diagnostics and decay constant of the \(\eta_q\) channel at the central input values. (a) Continuum and dimension-six fractions as functions of \(M^2\), the dashed horizontal lines marking the \(30\%\) continuum and \(5\%\) dimension-six bounds and the gray band the working window; (b) \(f_{\eta_q}\) versus \(M^2\), the heavy curve being the central continuum threshold, the two thin curves its \(\pm0.1~\mathrm{GeV}^2\) variation, and the dotted lines the window edges.}
	\label{fig:etaq}
\end{figure}

We plot the decay constant \(f_{\eta_q}\) as a function of the Borel parameter \(M^2\) in Fig.~\ref{fig:etaq}(b), and the two fractions that define the window in Fig.~\ref{fig:etaq}(a). The three criteria above, applied together with the restriction \(M^2\ge1~\mathrm{GeV}^2\), which we keep so that the \(1/M^2\) suppression of the higher-dimensional terms stays safe, fix the Borel window \(M^2 \in [1.00,\,1.46]~\mathrm{GeV}^2\). The upper edge is the point at which the continuum fraction reaches \(30\%\), the dimension-six fraction staying below its \(5\%\) bound throughout; the lower edge is the floor itself, a plateau still surviving above it, so that the restriction costs no window and only keeps the analysis on the safe side. Within the window the decay constant is stable: between the two edges \(f_{\eta_q}\) runs from \(0.1475\) to \(0.1502~\mathrm{GeV}\), a variation of \(1.8\%\), or \(0.0027~\mathrm{GeV}\), smaller than the \(0.004~\mathrm{GeV}\) uncertainty propagated into Table~\ref{Tab:fdecays}. The drift is monotonic, so that no sub-interval of the window is singled out; the value quoted in Table~\ref{Tab:fdecays} is taken at the midpoint, \(M^2=1.23~\mathrm{GeV}^2\), and represents the plateau as a whole, the drift within the window staying well below the \(0.004~\mathrm{GeV}\) uncertainty of the table.

\begin{figure}[htb]
	\begin{center}
		\begin{minipage}[t]{0.495\textwidth}
			\centering
			\includegraphics[width=\linewidth]{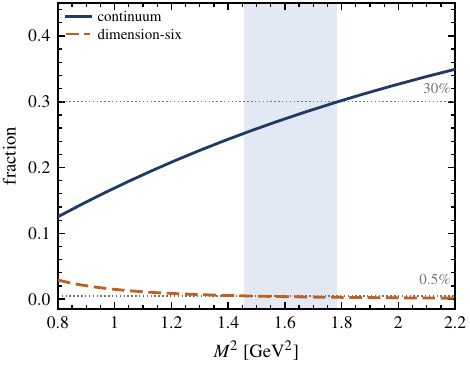}\\[1pt]{\small(a)}
		\end{minipage}\hfill
		\begin{minipage}[t]{0.495\textwidth}
			\centering
			\includegraphics[width=\linewidth]{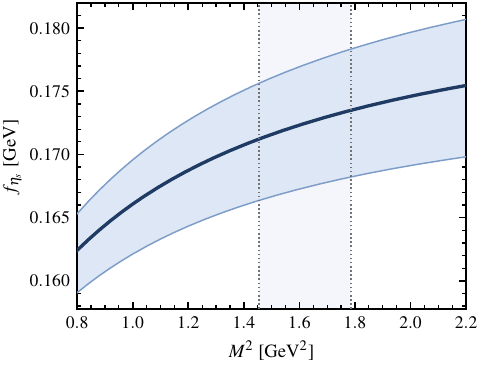}\\[1pt]{\small(b)}
		\end{minipage}
	\end{center}
	\caption{The same two quantities in the \(\eta_s\) channel, where the dimension-six bound is tightened to \(0.5\%\): (a) the continuum and dimension-six fractions and (b) \(f_{\eta_s}\) versus \(M^2\), with the same markings as in Fig.~\ref{fig:etaq}.}
	\label{fig:etas}
\end{figure}
The same criteria, with the dimension-six bound at its strange-channel value of \(0.5\%\), give the window \(M^2 \in [1.455,\,1.785]~\mathrm{GeV}^2\), and here the floor plays no role: the lower edge is the point at which the dimension-six fraction reaches its bound, well above \(1~\mathrm{GeV}^2\), while the upper edge is again the \(30\%\) continuum point. The two fractions and the decay constant \(f_{\eta_s}\) are drawn in Fig.~\ref{fig:etas}(a) and~(b), respectively. Within the window the decay constant is stable: between the two edges \(f_{\eta_s}\) runs from \(0.1712\) to \(0.1735~\mathrm{GeV}\), a variation of \(1.33\%\), or \(0.0023~\mathrm{GeV}\), below the \(0.004~\mathrm{GeV}\) uncertainty of Table~\ref{Tab:fdecays}. The drift is again monotonic, so that no sub-interval of the window is preferred either, and the quoted value, taken at the midpoint \(M^2=1.62~\mathrm{GeV}^2\), stands for the whole plateau rather than for the scale at which it happens to be read.

\begin{table}[htb]
	\renewcommand\arraystretch{1.3}
	\center
	\normalsize
	\caption{The flavor decay constants \(f_{\eta_q}\) and \(f_{\eta_s}\) from the BFTSR approach, compared with the QCDSR, mixing-fit and LQCD results. The errors of the first row are the \(\pm1\sigma\) values of the Monte Carlo ensemble, defined as its \(68\%\) central interval; the root-mean-square deviations of the same ensemble, which enter the Gaussian cross-check of Table~\ref{Tab:R}, are \(0.0036~\mathrm{GeV}\) in both channels.}
	\label{Tab:fdecays}
	\begin{tabular}{l c c}
		\hline
		References & \(f_{\eta_q}\) [GeV] & \(f_{\eta_s}\) [GeV] \\
		\hline
		This work (BFTSR) & \(0.149\pm0.004\) & \(0.172\pm0.004\) \\
		QCDSR~2000~\cite{DeFazio:2000my} & \(0.144\pm0.004\) & \(0.178\pm0.004\) \\
		Mixing fit~2018~\cite{Qin:2017gzl} & --- & \(0.157\)--\(0.170\) \\
		LQCD~2018~\cite{Ottnad:2017bjt} & \(0.125\pm0.008\) & \(0.178\pm0.004\) \\
		LQCD~2025~\cite{Ottnad:2025zxq} & \(0.139\pm0.004\) & \(0.171\pm0.003\) \\
		\hline
	\end{tabular}
\end{table}

All flavor decay constants in this paper are given in the FKS current convention of \(J^q_{\mu 5}\) and \(J^s_{\mu 5}\), with no basis rotation or rescaling by \(f_\pi\). The resulting constants, evaluated at the scale \(\mu_0=1~\mathrm{GeV}\), are collected in Table~\ref{Tab:fdecays} together with the earlier QCDSR, mixing-fit and LQCD determinations. Our result agrees, within the respective uncertainties, with the QCDSR~2000 prediction~\cite{DeFazio:2000my}, with the mixing-fit result of Ref.~\cite{Qin:2017gzl}~\footnote{The mixing-fit entry is not a correlator determination but a fit to the \(\eta\)--\(\eta'\) mixing, so that its interval is the span covered by the parameter sets that fit the data, not the uncertainty of a single determination.}, and with the LQCD determination of Ref.~\cite{Ottnad:2025zxq}, the largest pull in this comparison being \(1.8\sigma\) in \(f_{\eta_q}\); only the \(f_{\eta_q}\) of the earlier lattice result~\cite{Ottnad:2017bjt}, \(0.125\pm0.008~\mathrm{GeV}\), lies further away, \(2.7\sigma\) below ours.

\subsection{Mixing angles and the gluonium content}\label{sec:mixing}

Before inverting for the glueball mass, the mixing angles are fixed as external inputs. Their role is twofold: the values themselves, and the effect of the decay-constant choice on them, are fixed here, while Sec.~\ref{sec:sensitivity} gives the response of \(m_G\) to each angle over its full band. In the QF basis, the SO and QF angles are not independent but are related by the rotation that connects the two bases, Eq.~(\ref{eq:theta-phi}).

A recent LHCb determination from the \(B^{0}_{(s)}\to J/\psi\,\eta^{(\prime)}\) branching fractions quotes \(\phi_p=(41.6^{+1.0}_{-1.2})^\circ\), compatible with the value used below, and, for the gluonic angle, \mbox{\(|\phi_G|=(28.1^{+3.9}_{-4.0})^\circ\)}~\cite{LHCb:2025etamix}. We do not use the latter, for three reasons. As Eq.~(1) of that work shows, it is defined in an ansatz in which the glueball couples to the physical \(\eta^{\prime}\) flavor direction only, so that the \(\eta\) carries no gluonium and the \(\eta^{\prime}\) \(q\bar q\) amplitudes are scaled by a common \(\cos\phi_G\); its identification with our singlet rotation would require an additional mapping, as in the KLOE comparison below. It is also obtained from the deficit of the \(\eta^{\prime}\) \(q\bar q\) amplitude in a tree-level \(b\to c\bar c q\) transition, to which a pure \(|gg\rangle\) component does not contribute, so that it never enters a mass relation. Finally, the single flavor angle of that fit is taken with \(f_{\eta_s}=f_{\eta_q}\), while the two cross-species ratios quoted there (defined in its Eqs.~(7) and~(8)) give \(\phi_p=46.9^\circ\) and \(36.6^\circ\), a spread of the size expected from \(R=1.158\) in this work.

We take as reference the published KLOE global fit. It keeps the gluonium admixture, supersedes the earlier KLOE measurement~\cite{KLOE:2006guu}, and gives the QF \(\eta\)--\(\eta'\) pseudoscalar mixing angle \(\phi_p=(40.4\pm0.6)^\circ\)~\cite{Ambrosino:2009aa}, which translates through Eq.~(\ref{eq:theta-phi}) into \(\theta=(-14.3\pm0.6)^\circ\); the admixture itself is the angle that enters \(U_1(\phi_G)\) in Eq.~(\ref{eq:rotations}). The same fit leaves the fractional gluonium content of the \(\eta'\) free, parametrizes it as \(Z_G=\sin\phi_G\), and obtains \(Z_G^2=0.12\pm0.04\)~\cite{Ambrosino:2009aa}, solving to \(|\phi_G|=(20.3\pm3.5)^\circ\), which replaces the value adopted in earlier three-state fits~\cite{Zhang:2025yeu}; the four-ratio check below supplies an approximate handle on these angles. KLOE sets \(U_{13}=0\), whereas here \(U_{13}^2=\sin^2\theta\sin^2\phi_G=0.00354\) and \(U_{23}^2=\cos^2\theta\sin^2\phi_G=0.0591\) at the central angles, so that the gluonium fraction \(Z_G^2=0.0626\) found here is a different object from the KLOE projection \(U_{23}^2\). In the analytic expressions below the angle enters with its negative value, \(\phi_G<0\), whereas its magnitude \(|\phi_G|\) is quoted wherever a numerical value is given: the ratios do not fix the sign, and we choose the negative branch for the subsequent rotation, since the glueball mass depends on \(\phi_G\) only through \(\cos\phi_G\). Finally, because \(\theta\) and \(\phi_p\) are tied by Eq.~(\ref{eq:theta-phi}), they are propagated as a single fully correlated input which, through \(\theta=\phi_p-\theta_i\), fixes the mixing matrix \(U\) and hence every entry of the mass-matrix identity below, rather than entering through a separate two-state decomposition of the anomaly elements.

\begin{figure}[htb]
  \begin{center}

    \includegraphics[width=0.94\linewidth]{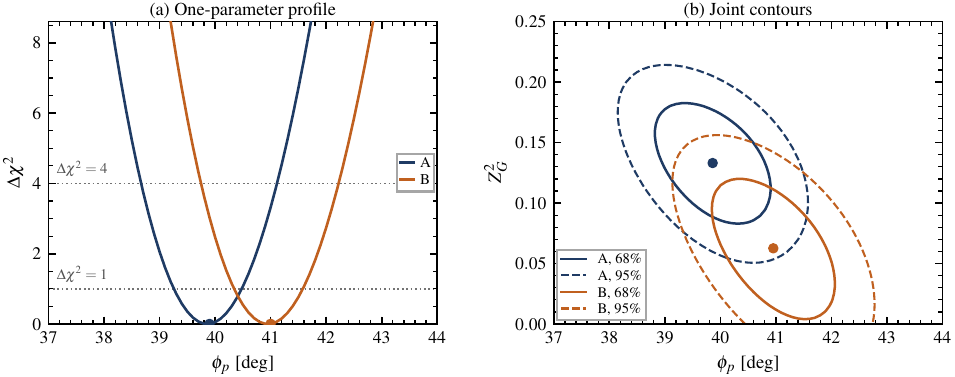}
  \end{center}
  \caption{Determination of the pseudoscalar mixing angle \(\phi_p\) from four KLOE fit outputs, compared with the two sets of decay constants and with the complete \(\eta'\to\gamma\gamma\) relation of Eq.~(\ref{eq:y1}); the two scenarios are labeled A (the KLOE decay constants) and B (the decay constants determined here) throughout the figure. (a) The profiled \(\Delta\chi^2\) as a function of \(\phi_p\), obtained after minimizing over \(Z_G^2\) and the five nuisance pulls of the fit (\(Z_q\), \(Z_s\), \(m_s/\bar m\), \(r\) and \(\psi_V\)); the dotted lines mark the one-parameter reference levels 1 and 4, and the minima sit at \(\phi_p=39.9^\circ\) for the KLOE inputs (\(f_{\eta_q}=f_\pi\), \(r=0.740\)) and at \(41.0^\circ\) for the decay constants obtained here (\(r=0.864\), \(f_\pi/f_{\eta_q}=0.874\)). (b) The corresponding \(68\%\) (solid) and \(95.45\%\) (dashed) contours in the \((\phi_p,Z_G^2)\) plane, with the same color coding and the best-fit points marked. With two fitted parameters the \(68.34\%\) and \(95.45\%\) contours of (b) sit at \(\Delta\chi^2=2.30\) and \(6.18\), respectively, whereas the intervals quoted in the text are the \(\Delta\chi^2=1\) widths of the profile in (a), taken one parameter at a time. The shift from A to B is \(1.09^\circ\). The shift from the published KLOE value to B is \(0.55^\circ\).}
  \label{fig:phiP}
\end{figure}

Since the KLOE angles were obtained with decay constants different from those determined here, we compare two normalizations in a reduced objective. The decay constants enter that fit through the \(\eta'\to\gamma\gamma\) ratio alone, namely through the two normalizations of its amplitude,
\begin{equation}
\frac{\Gamma(\eta'\to\gamma\gamma)}{\Gamma(\pi^0\to\gamma\gamma)}
=\frac19\Big(\frac{m_{\eta'}}{m_{\pi^0}}\Big)^{3}
\Big[5\,\frac{f_\pi}{f_{\eta_q}}\cos\phi_G\sin\phi_p
+\sqrt2\,\frac{f_\pi}{f_{\eta_s}}\cos\phi_G\cos\phi_p\Big]^2,
\label{eq:y1}
\end{equation}
which already has the full normalization of Eq.~(1.4) of Ref.~\cite{Ambrosino:2009aa}. In scenario A we set \(f_{\eta_q}=f_\pi\), the second normalization then reading \(f_\pi/f_{\eta_s}=r\). Both the pion decay constant and the neutral-pion mass are the PDG values, \(f_\pi=130.2\pm1.2\)~MeV and \(m_{\pi^0}=134.98\)~MeV~\cite{ParticleDataGroup:2026}, quoted explicitly because these are the only two places where they enter, the amplitude normalizations and the phase-space factor. The bracket of Eq.~(\ref{eq:y1}) can be written as \((f_\pi/f_{\eta_q})\big[5\cos\phi_G\sin\phi_p+\sqrt2\,r\cos\phi_G\cos\phi_p\big]\), so that the two constants separate into an overall scale and a shape: at fixed angles and fixed \(r\) the whole \(\gamma\gamma\) amplitude scales with \(f_\pi/f_{\eta_q}=0.874\), i.e.\ the rate with \(0.874^2=0.764\), relative to the KLOE normalization, while the change of \(r\) from \(0.740\) to \(0.864\) weights the second term only. The other three ratios entering the fit do not involve the decay constants at all.

We minimize a diagonal \(\chi^2\), built from the four ratios \(y_1\)--\(y_4\), over \((\phi_p,\cos^2\phi_G)\), with Gaussian pulls on the two amplitude normalizations \(Z_q\) and \(Z_s\), on the SU(3)-breaking ratio \(m_s/\bar m\), on the vector-mixing angle \(\psi_V\) and on \(r\). With the KLOE decay constants, scenario A gives \(\phi_p=39.9^\circ\), \(Z_G^2=0.133\) and \(|\phi_G|=21.4^\circ\) at \(\chi^2=0.6\) for \(\mathrm{ndof}=2\), within about \(1^\circ\) in the angle and \(0.013\) in the gluonium content of the published values \(40.4^\circ\), \(0.12\) and \(20.3^\circ\). Scenario B gives \(\phi_p=(40.95\pm0.73)^\circ\), \(\theta=(-13.75\pm0.73)^\circ\), \(Z_G^2\in[0.0241,0.1006]\) and \(|\phi_G|\in[8.93,18.49]^\circ\) at \(\Delta\chi^2=1\). For \(\chi^2=7.691\) the nominal two-degree-of-freedom tail probability is \(0.0214\), conditional on the diagonal Gaussian construction. Figure~\ref{fig:phiP} gives full profile widths of \(1.38^\circ\) and \(1.46^\circ\) for A and B.

The largest term is the squared \(y_1\) pull, \(3.50\) out of \(7.69\), i.e.\ about \(45\%\) of the total. The pulls, the input ratios, the size of this residual and the output-by-output comparison of the two solutions are given in Appendix~\ref{app:phiP}.

Between the two scenarios it is the gluonium content that moves, by a factor of two (from \(0.12\) to \(0.063\)), while the QF angle stays within \(0.6^\circ\) of its published value, i.e.\ within its \(1\sigma\) uncertainty. Even that large shift moves \(m_G\) by only \(0.020~\mathrm{GeV}\) at the central inputs, from \(1.765\) down to \(1.745~\mathrm{GeV}\), because the mass depends on \(\phi_G\) through \(\cos\phi_G\) rather than linearly; that is the quantitative reason why the gluonium angle, although it enters every entry of the mass-matrix identity, is not a lever on the mass. We use the central angles of B; the original Monte Carlo ranges are retained as a separate baseline, and the profiled negative branch they span is \([-18.49,-8.93]^\circ\).

The quantity that controls the inversion is the flavor ratio \(R=f_{\eta_s}/f_{\eta_q}\), or rather the combination \(\sqrt2R\) that multiplies the off-diagonal entry of the mass matrix. As argued in Sec.~\ref{sec:2A}, \(R\) has to be the ratio of the decay constants of the flavor states themselves, because it is the same object that the mass-matrix identity compares in its \((1,3)\) and \((2,3)\) rows. The baseline uses \(5\times10^5\) draws (a larger sample would not change the values at the precision quoted here). Each stochastic input is drawn from a normal distribution with standard deviation equal to half its range and clipped to its endpoints. We impose \(\theta=\phi_p-\theta_i\) and keep \(M_q^2=1.23\) and \(M_s^2=1.62~\mathrm{GeV}^2\) fixed in the simulation. The same sampled OPE parameters feed \(f_{\eta_q}\), \(f_{\eta_s}\), \(R\) and the inversion, so that the anomaly elements and \(m_G\) rest on exactly the draws that produce \(R\).

\subsection{The flavor ratio}\label{sec:R-direct}

The ratio is obtained draw by draw from the two decay constants of Eqs.~(\ref{eq:sumrule-fetaq}) and~(\ref{eq:sumrule-fetas}). Because \(f_{\eta_q}\) and \(f_{\eta_s}\) are reconstructed from the same set of OPE inputs, their uncertainties are positively correlated: a common upward (downward) shift of the shared condensates and quark masses moves both constants in the same direction. In the quotient this common-mode component drops out, and the propagated variance retains a covariance term,
\begin{equation}
\frac{\sigma_R^2}{R^2}\simeq
\left(\frac{\sigma_{\eta_s}}{f_{\eta_s}}\right)^2+
\left(\frac{\sigma_{\eta_q}}{f_{\eta_q}}\right)^2-
2\rho\,\frac{\sigma_{\eta_s}}{f_{\eta_s}}
\frac{\sigma_{\eta_q}}{f_{\eta_q}},
\label{eq:R-var}
\end{equation}
where \(\sigma_{\eta_s}\) and \(\sigma_{\eta_q}\) are the uncertainties of \(f_{\eta_s}\) and \(f_{\eta_q}\), and \(\rho\) is the correlation coefficient between the two channels. In the sample used here \(\rho=0.029\), so that the correlation is weak: the largest single uncertainty, that of the continuum thresholds, is not shared between the channels, and the covariance term removes only \(3\%\) of the variance that independent propagation assigns; Eq.~(\ref{eq:R-var}) then returns \(\sigma_R/R=3.1\%\), in agreement with the \(3.1\%\) measured over the sample. The jointly sampled Monte Carlo, in which the ratio is formed draw by draw, retains this small cancellation and gives
\begin{equation}
R=1.158^{+0.040}_{-0.038},
\label{eq:R-direct}
\end{equation}
whose quoted value is the median of the sampled distribution. At the central inputs the ratio is \(R=1.158\), i.e.\ \(\sqrt2R=1.637\), \(0.04\%\) below the median, so that the median and the central-input value coincide to the three decimals quoted; the band of Eq.~(\ref{eq:R-direct}) covers both, the inversion itself being performed draw by draw with the ratio exactly as sampled.

\begin{table}[htb]
	\renewcommand\arraystretch{1.3}
	\center
	\normalsize
	\caption{Comparison of theoretical determinations of the flavor ratio \(R=f_{\eta_s}/f_{\eta_q}\).}
	\label{Tab:R}
	\begin{tabular}{l l c}
		\hline
		Reference & Approach & \(R\) \\
		\hline
		This work (direct ratio, Monte Carlo, adopted) & BFTSR & \(1.158^{+0.040}_{-0.038}\) \\
		This work (direct ratio, Gaussian) & BFTSR & \(1.158\pm0.037\) \\
		FKS~1998~\cite{Feldmann:1998vh} & Phenomenological fit & \(1.25\pm0.06\) \\
		Ottnad \& Urbach~2018~\cite{Ottnad:2017bjt} & LQCD & \(1.42\pm0.09\) \\
		Ottnad et al.~2025~\cite{Ottnad:2025zxq} & LQCD & \(1.23\pm0.05\) \\
		Qin et al.~2018~\cite{Qin:2017gzl} & Mixing fit & \(1.2\)--\(1.3\) \\
		\hline
	\end{tabular}
\end{table}

The independent Gaussian propagation used for the second row of Table~\ref{Tab:R} propagates the root-mean-square deviations of the two constants, \(0.0036~\mathrm{GeV}\) in both channels, i.e.\ \(\sigma_{\eta_q}/f_{\eta_q}=2.4\%\) and \(\sigma_{\eta_s}/f_{\eta_s}=2.1\%\), with \(\rho=0\), dropping the covariance term, and returns \(R=1.158\pm0.037\); allowing for the measured \(\rho=0.029\) brings this to \(\pm0.036\), so that the covariance term amounts to \(3\%\) of the variance. The \(8\%\) by which the asymmetric band of Eq.~(\ref{eq:R-direct}) exceeds these widths is a matter of definition rather than of statistics: the sampled distribution is flat-topped, so that its \(68\%\) central half-width, \(0.039\), exceeds the root-mean-square deviation, \(0.036\). The ratio is therefore under control numerically, and the spread between two separately determined constants that plagued earlier mixed analyses does not arise here.

For the lattice and phenomenological fits in Table~\ref{Tab:R}, the ratio and its uncertainty are obtained from the quoted \(f_{\eta_q}\) and \(f_{\eta_s}\) by Gaussian error propagation; the mixing-fit row refers to the range scanned in Ref.~\cite{Qin:2017gzl}. The first row for this work is the adopted Monte Carlo result of Eq.~(\ref{eq:R-direct}), in which the ratio is formed between the two decay constants draw by draw and the shared OPE inputs are sampled jointly; the second row is the independent Gaussian cross-check discussed above.

\subsection{Pseudoscalar glueball mass and anomaly elements}\label{sec:glueball-mass}

The mass-matrix relation, Eq.~(\ref{eq:mass-matrix}), is a \(3\times3\) matrix equality. Expanded element by element it yields six matching relations, two diagonal and four off-diagonal conditions in the first two columns. Under the OZI/large-\(N_c\) approximation the off-diagonal density elements and the cross decay constants
vanish, \(\tilde J\) reduces to the unit matrix on the flavor block, and we use five conditions and test the sixth with \(G_q\). With \(A\equiv U^\dagger M^2U\) built from the mixing angles and the meson masses, the ratio of its \((1,3)\) and \((2,3)\) entries is fractional linear in \(m_G^2\) and, when equated to \(\sqrt2R\) as in Eq.~(\ref{eq:glueball-mass-relation}), determines \(m_G\), while the remaining entries fix the anomaly elements and the strange diagonal mass:
\begin{align}
G_q=\frac{f_{\eta_q}}{\sqrt2}\big(A_{11}-m_{qq}^2\big),\quad
G_s=\frac{f_{\eta_q}}{\sqrt2}A_{12}, \quad
G_g=\frac{f_{\eta_q}}{\sqrt2}A_{13},\quad
m_{ss}^2=A_{22}-\frac{G_s}{f_{\eta_s}}.
\end{align}
The \((1,2)\) and \((2,3)\) entries, using \(A_{23}=A_{32}\), return \(G_q=f_{\eta_s}A_{12}\) and \(G_g=f_{\eta_s}A_{23}\) as a residual test and an identity by construction, respectively. Since \(A\) is symmetric, \(A_{12}=A_{21}\) relates the two anomaly elements, read in row 1 as \(G_q/f_{\eta_s}\) and in row 2 as \(\sqrt2G_s/f_{\eta_q}\), and since the \((2,2)\) entry leaves \(m_{ss}^2\) free, \(G_s\) carries no over-determination. The two gluonium entries give the same \(G_g\) to machine precision (\(0.047~\mathrm{GeV}^3\) at the central inputs), because \(R\) is the direct ratio of the two decay constants and Eq.~(\ref{eq:glueball-mass-relation}) was used to define \(m_G\). What remains is a genuine over-determination of \(G_q\) alone: with \(m_{qq}^2\) fixed at its chiral value the \((1,1)\) entry gives \(G_q=0.0676\), whereas the \((1,2)\) entry, which does not involve \(m_{qq}^2\), gives \(0.0635~\mathrm{GeV}^3\), a \(6.1\%\) spread, so that the six relations over-determine the five quantities \(m_G\), \(G_q\), \(G_s\), \(G_g\) and \(m_{ss}^2\) by one. The non-strange diagonal element is fixed at the pion mass squared: at leading order \(m_{qq}^2\simeq m_\pi^2\), a relation that an \(\mathcal O(p^4)\) large-\(N_c\) analysis shows to persist at next-to-leading order~\cite{Feldmann:1998vh, Cheng:2008ss, Mathieu:2010kg}, the small value of \(m_{qq}^2\) relative to \(A_{11}\) leaving almost the whole of the \((1,1)\) entry to the anomaly. The inversion then yields the pseudoscalar glueball mass
\begin{equation}
m_G=1.744^{+0.169}_{-0.118}~\mathrm{GeV},
\end{equation}
with the \(1\sigma\) band \(1.626\)--\(1.913~\mathrm{GeV}\) and the \(2\sigma\) and \(3\sigma\) bands \(1.557\)--\(2.106\) and \(1.527\)--\(2.191~\mathrm{GeV}\), together with the anomaly matrix elements
\begin{align}
G_q &= 0.0674^{+0.0072}_{-0.0053}~\mathrm{GeV}^3,\\
G_s &= 0.0386^{+0.0047}_{-0.0035}~\mathrm{GeV}^3,\\
G_g &= 0.0464^{+0.0179}_{-0.0144}~\mathrm{GeV}^3.
\end{align}
The quoted uncertainty is dominated by the two continuum thresholds, which are not measured quantities: their \(\pm0.10~\mathrm{GeV}^2\) bands are sampled as inputs among the others and are already contained in the \(\pm0.004~\mathrm{GeV}\) errors of Table~\ref{Tab:fdecays}, so that the band above records the model variation of those inputs as much as their statistical spread.

With the off-diagonal density elements set to zero, the retained glueball anomaly is \(G_g\simeq0.70\,G_q\) and \(G_g\simeq1.2\,G_s\) at the central inputs, as expected once the \(\eta'\) carries a squared glue projection \(U_{23}^2\simeq0.059\) in this basis; with \(\phi_G\to0\) the mass relation would degenerate and \(G_g\) would vanish with the whole glueball row, so that a nonvanishing \(G_g\) is what singles out the physical solution.

As a consistency check the diagonal flavor masses are \(m_{qq}^2=0.018~\mathrm{GeV}^2\), held fixed at the PDG value \(m_{\pi^0}^2=(0.13498~\mathrm{GeV})^2\)~\cite{ParticleDataGroup:2026}, and
\(m_{ss}^2=0.469\pm0.008~\mathrm{GeV}^2\), the latter within \(0.1\%\) of the leading-order chiral value \(2m_K^2-m_\pi^2=0.469~\mathrm{GeV}^2\) (\(0.468\)--\(0.477~\mathrm{GeV}^2\) for charged/neutral kaon
masses)~\cite{Mathieu:2010kg}, i.e.\ well inside the reference interval \(0.455\)--\(0.483~\mathrm{GeV}^2\) of that work. This is a substantial improvement over the two-flavor reconstruction, which overshoots the chiral value from the same inputs because the gluonium piece of the \(\eta'\) mass, rotated back to the flavor basis, fell entirely on the \(s\bar s\) element with no channel to absorb it; in the six-entry matching it is shared between \(m_{ss}^2\) and \(G_s/f_{\eta_s}\).

The anomaly elements, by contrast, come out above the two-flavor values of Refs.~\cite{Zhang:2025yeu, Qin:2017gzl, Cheng:2008ss}, \(G_q=0.054\)--\(0.065\) and \(G_s=0.030\)--\(0.035~\mathrm{GeV}^3\), by about \(4\%\) and \(11\%\) relative to their upper ends. The difference is a truncation effect: in the two-flavor sector the anomalies are fixed by the \(\eta\)--\(\eta'\) masses through \(\phi_p\) alone, whereas the \((1,1)\) and \((2,2)\) entries of the six-entry matching also carry the glueball level weighted by the physical \(G\) row of \(U\), \(U_{31}^2m_G^2\simeq0.13~\mathrm{GeV}^2\) and \(U_{32}^2m_G^2\simeq0.065~\mathrm{GeV}^2\), which under OZI (\(m_{qg}^2=m_{sg}^2=0\)) can only be absorbed into the anomaly. The glueball anomaly \(G_g\) is insensitive to how the admixture is shared, being read off the \((1,3)\) and \((2,3)\) entries.

Finally, the over-determination is not exact: the \(6.1\%\) spread corresponds to a non-zero \((s,q)\) density element \(m_{sq}^2\simeq-0.024~\mathrm{GeV}^2\), of a size consistent with the \(N_c^{-1}\) suppression quantified in Sec.~\ref{sec:offdiag} and with the sign that reconciles the two rows. It is the one number by which the present ansatz is strained; how each of the four removed elements stands, and how far the largest of them can carry the mass, are the subject of Sec.~\ref{sec:offdiag}.

\section{Discussion}
\label{sec:discussion}

\subsection{The inverted mass against previous determinations}
\label{sec:disc-mass}

The two constants agree with the previous QCDSR, mixing-fit and LQCD determinations quoted in Sec.~\ref{sec:fdecays}, at the level stated there; that agreement concerns the constants one by one, whereas what governs the inversion is not their size but their ratio. Both were computed from one set of OPE inputs and through a consistent Borel-window selection, so that the ratio is free of the input-by-input spread that a comparison of separate determinations carries. The ratio \(R=1.158\), formed draw by draw from these two constants, lies below the range \(R\simeq1.2\)--\(1.4\) spanned by the determinations collected in Table~\ref{Tab:R}, about \(1.1\sigma\) away from the recent lattice result \(1.23\pm0.05\)~\cite{Ottnad:2025zxq}. The offset matters more than its size suggests: the inversion is steep in \(R\), so \(1.1\sigma\) is worth about \(0.18~\mathrm{GeV}\) in \(m_G\), enough to move the mass out of the earlier-estimate region but not into the lattice window; the two counterfactual masses are given at the end of this subsection.

The inversion returns the mass of Sec.~\ref{sec:glueball-mass}, \(m_G=1.744^{+0.169}_{-0.118}~\mathrm{GeV}\), the central value being the median of the ensemble.\footnote{The asymmetric errors are its \(\pm1\sigma\) deviations, that is, the \(68\%\) central interval of the sampled distribution, so that the quoted \(1\sigma\) band is the central value shifted by these errors at the quoted precision; the inversion at the central inputs returns \(1.745~\mathrm{GeV}\), \(1.7~\mathrm{MeV}\) above the median.} Three reference scales frame this number: modern LQCD calculations place the lightest \(0^{-+}\) glueball in the \(2.3\)--\(3.0~\mathrm{GeV}\) region~\cite{Morningstar:1997ff, Morningstar:1999rf, Chen:2005mg, Richards:2010ck, Gregory:2012hu, Chowdhury:2014mra, Sun:2017ipk, Gao:2024nzg} (a reference scale from pure-gauge studies, distinct from a mixed full-QCD level, as discussed in Sec.~\ref{sec:summary}), the BESIII candidate \(X(2370)\) lies near \(2.37~\mathrm{GeV}\)~\cite{BESIII:2010gmv, BESIII:2019wkp, BESIII:2023wfi}, and earlier QCDSR mixing analyses give \(m_G\simeq1.5~\mathrm{GeV}\)~\cite{Zhang:2025yeu}; an independent anomaly-driven analysis, by contrast, finds a pseudoscalar glueball below \(1.8~\mathrm{GeV}\) hard to accommodate once the parameters are reasonably constrained~\cite{Qin:2017gzl}. The present result moves upward from the sum-rule estimate by about \(0.25~\mathrm{GeV}\), and its \(1\sigma\) band now extends beyond the \(1.8~\mathrm{GeV}\) scale singled out in Ref.~\cite{Qin:2017gzl}, a scale that sits \(56~\mathrm{MeV}\) above the quoted median. It nevertheless stays below the glueball scales: the \(1\sigma\) band lies entirely below the \(X(2370)\) mass and below the lower edge of the lattice window, the \(2\sigma\) band stops at \(2.106~\mathrm{GeV}\), and even the \(3\sigma\) upper edge, \(2.191~\mathrm{GeV}\), stays below \(2.37~\mathrm{GeV}\). With the retained gluon--strange element included at the interval the closure fixes (Sec.~\ref{sec:offdiag}), \(m_G=1.744^{+0.29}_{-0.30}~\mathrm{GeV}\), i.e.\ the band \(1.44\)--\(2.03~\mathrm{GeV}\), whose upper end still stays below the lattice window.

An inverse-matrix treatment of the dispersion relation obeyed by the same correlation function returns \(m_G=(1.75\pm0.16)~\mathrm{GeV}\)~\cite{Li:2021gsx}, i.e.\ the same region. If the lattice window is taken at face value, the central value sits essentially on the \(\eta(1760)\) peak and far below \(X(2370)\), which would assign the lightest \(0^{-+}\) glueball to the \(\eta(1760)\) with \(X(2370)\) as its first excitation~\cite{Li:2024fko}, conditional on the truncations examined in Sec.~\ref{sec:offdiag}; the comparison with \(X(2370)\) is a discrepancy of \(3.7\sigma\) on the input band alone and \(2.2\sigma\) once the retained element is included, rather than a marginal one.

The origin of this gap is the flavor ratio. As emphasized in Ref.~\cite{Zhang:2025yeu}, the inverted mass grows with increasing \(f_{\eta_q}\) and decreasing \(f_{\eta_s}\), i.e.\ it decreases with \(R\), and the inversion is steep in it: at the central inputs \(\mathrm{d}\ln m_G/\mathrm{d}\ln R\simeq-2.34\), so that a change of \(R\) by \(1\%\) moves \(m_G\) by \(2.3\%\); this is a local statement: the dependence is fractional linear in \(m_G^2\) rather than a pure power law, so that shifts of several percent come out smaller than a linear extrapolation would suggest. At the central inputs, holding \(R\) at the FKS-type value \(1.25\) and keeping the mixing angles and masses of the present fit returns \(m_G=1.526~\mathrm{GeV}\), close to the earlier estimate, so that it is the direct ratio \(R=1.158\) that lifts the mass by \(0.219~\mathrm{GeV}\) on its own. The lift is therefore a consequence of determining the ratio from the two decay constants of the same flavor states, not of any refinement of the OPE inputs. Conversely, were \(R\) set at the recent lattice value \(1.23\), the inversion would return \(m_G\simeq1.561~\mathrm{GeV}\), further from both the \(X(2370)\) mass and the lattice window, not closer to them; reaching \(2.30\) and \(2.37~\mathrm{GeV}\) would require \(R=1.073\) and \(1.068\), i.e.\ decreases of \(0.085\) and \(0.090\), respectively, in the direction opposite to the lattice determinations. The ratio alone, taken within its uncertainty, therefore cannot close the gap, and the question becomes how much of it the rest of the input set could supply.

\subsection{Sensitivity to the remaining inputs}\label{sec:sensitivity}

\begin{figure}[htbp]
  \centering

    \includegraphics[width=0.94\linewidth]{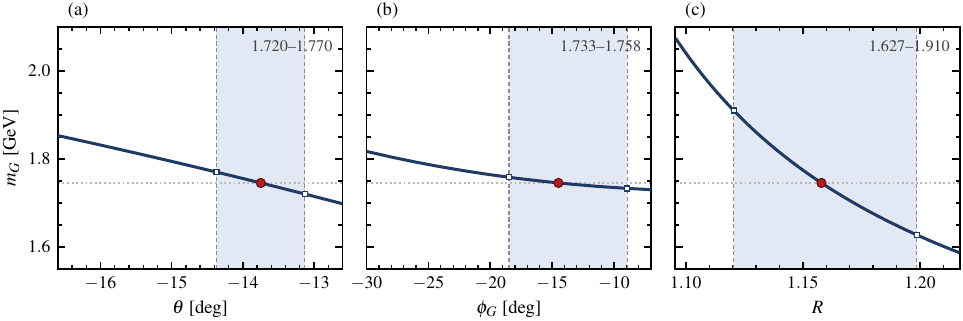}
  \par
  \caption{Sensitivity of the inverted glueball mass \(m_G\) to the external mixing angles and the flavor ratio, all other inputs at their central values: (a) \(m_G\) versus \(\theta=\phi_p-\theta_i\), (b) versus \(\phi_G\) over its negative branch, and (c) versus \(R=f_{\eta_s}/f_{\eta_q}\), the ratio entering Eq.~(\ref{eq:glueball-mass-relation}) as \(\sqrt2R\). Red dots mark the central values and blue shading the \(1\sigma\) ranges; the fine horizontal line is the central \(m_G\), the mass span within each band is printed in the panel, and the dashed vertical lines in (a) and (b) give the baseline sampling limits.}
  \label{fig:sensitivity}
\end{figure}

The mixing angles are fixed externally and cannot supply the difference. Along the one-parameter profiles of Fig.~\ref{fig:sensitivity}, varying \(\theta\) alone gives \(1.720\)--\(1.770~\mathrm{GeV}\) and varying \(\phi_G\) alone gives \(1.733\)--\(1.758~\mathrm{GeV}\). The baseline samples \(\phi_p\in[40.33,41.57]^\circ\), the \(\pm0.6^\circ\) band drawn about the refitted angle of Sec.~\ref{sec:mixing}, and \(\phi_G\in[-18.49,-8.93]^\circ\), the profiled negative branch; both are marked by the dashed vertical lines of Fig.~\ref{fig:sensitivity}.

\begin{table}[htbp]
	\renewcommand\arraystretch{1.06}
	\center
	\normalsize
	\setlength{\tabcolsep}{6pt}
	\caption{Shift of \(m_G\) when one input is moved to either end of its Monte Carlo range, all other inputs held fixed; the units of the inputs are given in brackets, and \(\kappa=\langle\bar{s}s\rangle/\langle\bar{q}q\rangle\). The last three rows give an eight-input mass-raising corner and two same-direction endpoint tests, with the resulting \(m_G\) in parentheses.}
	\label{Tab:cond}
	\begin{tabular}{l c c c}
		\hline
		Input & Range & \multicolumn{2}{c}{\(\Delta m_G\) [MeV]} \\
		& & low & high \\
		\hline
		\(\langle\bar{q}q\rangle\) [GeV\(^3\)] & \([-0.0253, -0.0219]\) & \(+8\) & \(-15\) \\
		\(\langle\alpha_sG^2\rangle\) [GeV\(^4\)] & \([0.027, 0.049]\) & \(-7.4\) & \(+7.4\) \\
		\(\langle g_s\bar{q}q\rangle^2\) [\(10^{-3}\)GeV\(^6\)] & \([1.39, 2.83]\) & \(-9.4\) & \(+10.2\) \\
		\(\langle g_s^2\bar{q}q\rangle^2\) [\(10^{-3}\)GeV\(^6\)] & \([4.94, 10.0]\) & \(-4.4\) & \(+4.6\) \\
		\(\langle g_s\bar{s}s\rangle^2\) [\(10^{-3}\)GeV\(^6\)] & \([1.03, 2.08]\) & \(+0.9\) & \(-0.9\) \\
		\(\kappa\) & \([0.71, 0.77]\) & \(-7.5\) & \(+7.7\) \\
		\(m_0^2\) [GeV\(^2\)] & \([0.78, 0.82]\) & \(+0.1\) & \(-0.1\) \\
		\(m_s(2\,\mathrm{GeV})\) [GeV] & \([0.0922, 0.0936]\) & \(-3.5\) & \(+3.5\) \\
		\hline
		\(s_0^{\eta_q}\) [GeV\(^2\)] & \([0.85, 1.05]\) & \(-120\) & \(+150\) \\
		\(s_0^{\eta_s}\) [GeV\(^2\)] & \([1.20, 1.40]\) & \(+147\) & \(-94\) \\
		\hline
		mass-raising corner & --- & \multicolumn{2}{c}{\(+45\) (\(1.790~\mathrm{GeV}\))} \\
		all high & --- & \multicolumn{2}{c}{\(+31\) (\(1.777~\mathrm{GeV}\))} \\
		all low & --- & \multicolumn{2}{c}{\(-45\) (\(1.701~\mathrm{GeV}\))} \\
		\hline
	\end{tabular}
\end{table}

The OPE inputs are equally inert. Table~\ref{Tab:cond} moves one input at a time to the two ends of the range sampled in the Monte Carlo, all the others held fixed. The largest single effect is that of the quark condensate, \(+8\) and \(-15~\mathrm{MeV}\) over its asymmetric range; the four-quark condensate \(\langle g_s\bar{q}q\rangle^2\) follows at about \(10~\mathrm{MeV}\), the ratio \(\kappa=\langle\bar{s}s\rangle/\langle\bar{q}q\rangle\) at about \(8~\mathrm{MeV}\), the gluon condensate at \(\pm7~\mathrm{MeV}\) and the strange quark mass at \(3.5~\mathrm{MeV}\), while \(\langle g_s^2\bar{q}q\rangle^2\), \(\langle g_s\bar{s}s\rangle^2\) and \(m_0^2\) stay within \(5~\mathrm{MeV}\). Pushing all eight non-threshold inputs at once to the end that raises the mass gives \(m_G=1.790~\mathrm{GeV}\), i.e.\ \(+45~\mathrm{MeV}\), or \(7.2\%\) of the \(0.63~\mathrm{GeV}\) gap; putting all ten listed inputs at their upper or lower endpoints gives \(1.777\) or \(1.701~\mathrm{GeV}\). Across all 1024 endpoint combinations the range is \(1.530\)--\(2.223~\mathrm{GeV}\) at the fixed central angles and remaining inputs.

The continuum thresholds are the exception. Table~\ref{Tab:cond} shows that \(s_0^{\eta_q}\) and \(s_0^{\eta_s}\) are by far the most effective single inputs: their \(\pm0.1~\mathrm{GeV}^2\) ranges shift \(m_G\) by \(-120\)/\(+150\) and \(+147\)/\(-94~\mathrm{MeV}\), an order of magnitude more
than any condensate, and together they dominate the width of the Monte Carlo band. Treated as phenomenological inputs, they are the values that keep the Borel plateaus of \(f_{\eta_q}(M^2)\) and \(f_{\eta_s}(M^2)\) flat within the truncation error, so that their ranges already encode the model dependence of the continuum ansatz, the residual gap being a problem of the continuum description and of the OPE truncation rather than of the numerical values of the condensates.

The window choice itself carries little weight. Over the two windows of Sec.~\ref{sec:fdecays} the criteria stay comfortably satisfied, the continuum fraction rising toward its \(30\%\) bound in both channels while the dimension-six fraction remains below \(5\%\) in the \(\eta_q\) channel and \(0.5\%\) in the \(\eta_s\) one. Across each window the central values drift by \(1.81\%\) and \(1.33\%\), below the half-widths of the propagated bands, so that no point of the window is singled out, and taking both windows from their lower to their upper endpoints changes \(R\) by about \(-0.47\%\), well inside its uncertainty. This comparison uses separate Borel scales in the two channels.

\begin{figure}[htb]
	\centering
	\includegraphics[width=0.7\textwidth]{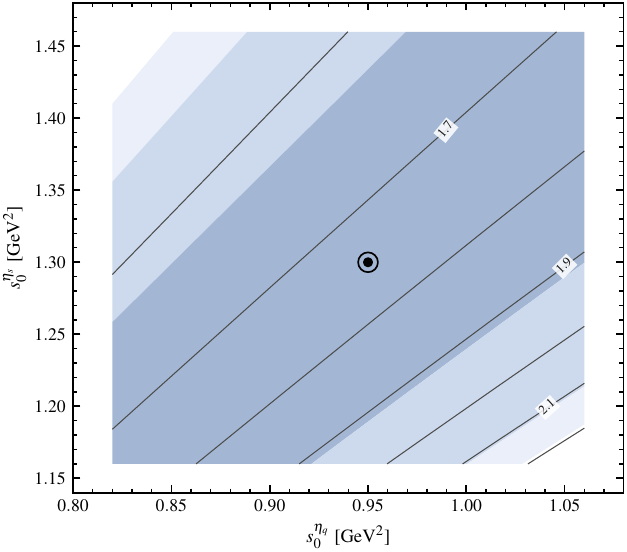}
	\caption{Inverted glueball mass over the continuum-threshold plane, \(m_G(s_0^{\eta_q},s_0^{\eta_s})\), with all other inputs at their central values. Lines of constant \(m_G\), spaced by \(0.1~\mathrm{GeV}\), range from \(1.6\) to \(2.2~\mathrm{GeV}\) within the grid; the shaded bands cover the part of the plane in which \(m_G\) falls inside the \(1\sigma\) (\(1.626\)--\(1.913~\mathrm{GeV}\)), \(2\sigma\) (\(1.557\)--\(2.106~\mathrm{GeV}\)) and \(3\sigma\) (\(1.527\)--\(2.191~\mathrm{GeV}\)) ranges. The black dot is the central point \((0.95,1.30)~\mathrm{GeV}^2\), at \(m_G=1.745~\mathrm{GeV}\); the grid maximum, \(2.299~\mathrm{GeV}\) (rounded to \(2.30~\mathrm{GeV}\)), sits at its lower-right corner, and the \(X(2370)\) level is not reached anywhere inside it.}
	\label{fig:s0map}
\end{figure}

Figure~\ref{fig:s0map} shows how far the thresholds can carry the mass: \(m_G\) is mapped over a box extending somewhat beyond the sampled range, all the other inputs at their central values. The mass varies from \(1.504\) to \(2.299~\mathrm{GeV}\), growing with \(s_0^{\eta_q}\) and falling with \(s_0^{\eta_s}\), so that its highest value sits at the corner of the box in which \(s_0^{\eta_q}\) is largest and \(s_0^{\eta_s}\) smallest; the \(X(2370)\) level lies above the whole box, while the central point \((0.95,1.30)~\mathrm{GeV}^2\) gives \(1.745~\mathrm{GeV}\). With the remaining inputs fixed, the maximum is \(2.121~\mathrm{GeV}\) in the sampled threshold box and \(2.299~\mathrm{GeV}\) on the extended grid. Neither reaches \(2.37~\mathrm{GeV}\). Pinning \(m_G\) to within \(0.2~\mathrm{GeV}\) would need \(s_0\) to be fixed by an independent criterion, for instance a finite-width continuum or the position of the first radial excitation. The external inputs are therefore exhausted: the angles move the mass by a few tens of MeV, the condensates by at most \(0.05~\mathrm{GeV}\), and the thresholds, which carry the whole width of the band, give a maximum just below \(2.30~\mathrm{GeV}\), and that only when both thresholds are pushed beyond their sampled ranges, to the outer corner of the box at once. One further handle remains, one that the central analysis sets to zero rather than fixing by measurement, and that Sec.~\ref{sec:offdiag} retains and bounds: the off-diagonal density elements of the flavor-basis mass matrix. Of the four it is the gluon--strange element \(m_{sg}^2\) that enters the two rows defining \(m_G\), and this is what makes it the remaining route to the high-mass end; the flavor elements \(m_{qs}^2=m_{sq}^2\) leave the mass untouched, as Sec.~\ref{sec:offdiag} shows.

\subsection{Off-diagonal density elements}\label{sec:offdiag}

\begin{table}[htb]
	\renewcommand\arraystretch{1.15}
	\center
	\normalsize
	\caption{The four off-diagonal density elements of the flavor-basis mass matrix: their order in large-\(N_c\), the bound that order implies at \(N_c=3\), and the numerical value. The two flavor elements share their order and bound and are therefore listed on one line. Each bound is the diagonal entry of the row that sets the scale---\(m_{ss}^2\) for \(m_{sg}^2\) and \(m_{qs}^2\), \(m_{qq}^2\) for \(m_{qg}^2\)---divided by the suppression its own order implies, \(\sqrt{N_c}\) or \(N_c\); \(m_{qg}^2\) is in addition proportional to \(\bar m/m_s\), and the bound quoted is that before the factor. The value column collects three quantities of different standing: for \(m_{sg}^2\) the interval fixed by the closure, Eq.~(\ref{eq:mG-msg}); for \(m_{qs}^2=m_{sq}^2\) the value implied by the \((1,1)\)--\((1,2)\) residual of the present over-determination; and for \(m_{qg}^2\) an order-of-magnitude estimate alone. The range \(-0.05\) to \(0.03~\mathrm{GeV}^2\) fitted in Ref.~\cite{Cheng:2008ss} is not an input of the inversion; it appears in the text and in Fig.~\ref{fig:msg} only to show how far the element can move the mass.}
	\label{Tab:offdiag}
	\vspace{2pt}
	\begin{tabular}{l c c c}
		\hline
		Element & order in \(N_c\) & bound [GeV\(^2\)] & value [GeV\(^2\)] \\
		\hline
		\(m_{sg}^2\) & \(N_c^{-1/2}\) & \(0.270\) & \(0.00\pm0.017\) \\
		\(m_{qg}^2\) & \(N_c^{-1/2}\) & \(0.011\) & \(\lesssim0.002\) \\
		\(m_{qs}^2=m_{sq}^2\) & \(N_c^{-1}\) & \(0.156\) & \(-0.024\) \\
		\hline
	\end{tabular}
\end{table}

The four elements removed by the truncation, including the \(m_{sq}^2\) extracted in Sec.~\ref{sec:glueball-mass}, do not all have the same standing. In the large-\(N_c\) counting of Refs.~\cite{tHooft:1973alw, Witten:1979kg, Veneziano:1979ec, Cheng:2008ss} the diagonal masses are \(O(1)\), the glueball off-diagonal elements \(m_{qg}^2\) and \(m_{sg}^2\) are \(O(1/\sqrt{N_c})\), and the flavor ones \(m_{qs}^2\) and \(m_{sq}^2\) are \(O(1/N_c)\), while the anomaly elements follow the same pattern, \(O(1)\) for \(|g\rangle\) and \(O(1/\sqrt{N_c})\) for \(|\eta_q\rangle\) and \(|\eta_s\rangle\). The powers are fixed by the number of gluon exchanges each operator needs, not by any fit: \(\bar qq\to gg\) costs one factor \(1/\sqrt{N_c}\), and \(\bar ss\to\bar qq\) a second one, since it is a double quark annihilation forbidden by the OZI rule. For \(N_c=3\) the two suppressions read \(0.58\) and \(0.33\); measured against the diagonal entry of the same row they allow \(|m_{sg}^2|\lesssim0.270~\mathrm{GeV}^2\), \(|m_{qs}^2|\lesssim0.156~\mathrm{GeV}^2\) and \(|m_{qg}^2|\lesssim0.011~\mathrm{GeV}^2\). The last of the three is in addition proportional to \(\bar m/m_s\), since its operator carries the light quark mass; the bound quoted is that before this extra factor, which is why only an order-of-magnitude estimate, rather than a fit, can be given for it
(Table~\ref{Tab:offdiag}).

Three of the four bounds are met comfortably. The \((1,1)\)--\((1,2)\) residual corresponds to \(|m_{sq}^2|=0.024~\mathrm{GeV}^2\), i.e.\ \(5.1\%\) of \(m_{ss}^2\) or \(15\%\) of the \(N_c^{-1}\) bound, so that the \(N_c^{-1}\) counting survives with the element sitting well inside its bound; \(m_{qg}^2\) is suppressed both by \(1/\sqrt{N_c}\) and by \(\bar m/m_s\), while the fitted range of \(m_{sg}^2\), \(-0.05\) to \(0.03~\mathrm{GeV}^2\), has endpoint magnitudes of \(18.5\%\) and \(11.1\%\), respectively, of the quoted \(0.270~\mathrm{GeV}^2\) bound. What matters equally is which entry each element is measured against. With the truncation the off-diagonal entries of \(A\) are \(A_{12}=0.368\), \(A_{13}=0.448\), and \(A_{23}=0.274~\mathrm{GeV}^2\), each carried by the anomaly rather than by the corresponding density element, so that \(m_{sq}^2=-0.024~\mathrm{GeV}^2\) moves \(A_{12}\) by \(6.5\%\) while \(m_{sg}^2=0.03~\mathrm{GeV}^2\), the upper end of the range fitted in Ref.~\cite{Cheng:2008ss}, amounts to \(11\%\) of \(A_{23}(0)\). Solving again for \(m_G\) at fixed angles and decay constants with \(m_{sg}^2\) at the upper end of that range raises \(A_{23}\) from \(0.274\) to \(0.492~\mathrm{GeV}^2\), a \(79.6\%\) increase.

A non-zero element is not a passive correction, because \(A_{13}\) and \(A_{23}\) have to return one and the same glueball anomaly. With \(m_{qg}^2=0\) the \((1,3)\) and \((2,3)\) relations read
\(f_{\eta_s}(A_{23}-m_{sg}^2)=\frac{1}{\sqrt2}f_{\eta_q}A_{13}\); since \(A_{13}\) and \(A_{23}\) are linear in \(m_G^2\), with coefficients \(U_{31}U_{33}\) and \(U_{32}U_{33}\), the system is linear in \(m_G^2\) and solves in closed form,
\begin{equation}
m_G^2(m_{sg}^2)=m_G^2(0)+C\,m_{sg}^2,\qquad
C=\frac{f_{\eta_s}}{U_{33}\big(f_{\eta_s}U_{32}-\frac{1}{\sqrt2}f_{\eta_q}U_{31}\big)}
\simeq51.94,
\label{eq:mG-msg}
\end{equation}
with \(m_G^2(0)=3.047~\mathrm{GeV}^2\), i.e.\ \(1.745~\mathrm{GeV}\), at the central inputs, and a local slope \(\mathrm{d}m_G/\mathrm{d}m_{sg}^2=C/(2m_G)\simeq14.9~\mathrm{GeV}^{-1}\); \(m_{qg}^2\) at the size the quark-mass ratio allows displaces the mass by about \(2\%\). The anomaly grows with \(m_{sg}^2\), from \(G_g=0.0472\) to \(0.0797~\mathrm{GeV}^3\) at \(0.03~\mathrm{GeV}^2\), because the \((2,3)\) row fixes only the combination \(m_{sg}^2+G_g/f_{\eta_s}\); along the same curve \(A_{12}\) inherits the term \(U_{31}U_{32}\,m_G^2\), so that \(G_s\) rises from \(0.0387\) to \(0.0436~\mathrm{GeV}^3\), while \(m_{ss}^2\) follows the rise of \(m_G\) itself, from \(0.469\) to \(0.473~\mathrm{GeV}^2\), the gains of the two terms of the \((2,2)\) row largely canceling. An independent determination of \(G_g\), from \(J/\psi\to\gamma G\) or from a glueball width, would be needed to separate the two.

\begin{figure}[htb]
	\centering

    \includegraphics[width=0.86\textwidth]{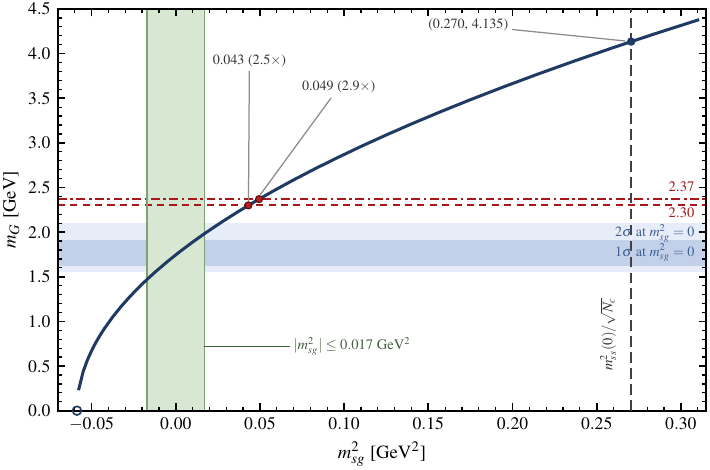}
	\caption{The inverted glueball mass as a function of the gluon--strange density element \(m_{sg}^2\), from Eq.~(\ref{eq:mG-msg}), at the central inputs (solid curve), with fixed blue reference bands for the \(1\sigma\) (dark) and \(2\sigma\) (light) Monte Carlo intervals at \(m_{sg}^2=0\). No pointwise propagation is implied. The open circle marks the excluded \(m_G=0\) boundary. The green vertical band is the interval the closure fixes, \(|m_{sg}^2|\le0.017~\mathrm{GeV}^2\); the vertical dashed line is the large-\(N_c\) bound \(m_{ss}^2(0)/\sqrt{N_c}\simeq0.270~\mathrm{GeV}^2\), where \(m_G\simeq4.135~\mathrm{GeV}\); the filled circles mark where the central curve reaches \(2.30\) and \(2.37~\mathrm{GeV}\), at \(m_{sg}^2=0.043\) and \(0.049~\mathrm{GeV}^2\), respectively, or \(2.5\) and \(2.9\) times the quoted half-width of \(0.017~\mathrm{GeV}^2\), i.e.\ at \(16\%\) and \(18\%\) of the bound. The horizontal lines are \(2.37~\mathrm{GeV}\) (dash-dotted, \(X(2370)\)) and \(2.30~\mathrm{GeV}\) (dashed, lower edge of the lattice window).}
	\label{fig:msg}
\end{figure}

Figure~\ref{fig:msg} draws Eq.~(\ref{eq:mG-msg}) from the positive-mass threshold near \(m_{sg}^2=-0.059~\mathrm{GeV}^2\) up to \(0.315~\mathrm{GeV}^2\), with the zero-point Monte Carlo intervals held fixed. The element is a strong lever: over the fitted range \(-0.05\) to \(0.03~\mathrm{GeV}^2\) the mass runs from \(0.671\) to \(2.146~\mathrm{GeV}\), by almost \(1.5~\mathrm{GeV}\), an order of magnitude more than any condensate moves it. It is not, however, a free lever: the closure fixes it to an interval rather than to a scan. At fixed \(A_{23}\), the explicit density term \(m_{sg}^2\) reduces the anomaly contribution \(G_g/f_{\eta_s}\) by the same signed amount. Along the solution of Eq.~(\ref{eq:mG-msg}), however, \(\mathrm{d}A_{23}/\mathrm{d}m_{sg}^2=U_{32}U_{33}C\simeq7.27\). For the following estimate we compare the explicit term with \(A_{23}(0)\), and the accuracy at which the closure reproduces its own anomaly elements is set by the \(6.1\%\) spread between the two readings of \(G_q\); requiring \(|m_{sg}^2|/A_{23}(0)\) to stay within that tolerance gives \(|m_{sg}^2|\le0.017~\mathrm{GeV}^2\), i.e.\ \(6.3\%\) of the bound. The closure therefore returns \(m_{sg}^2=0.00\pm0.017~\mathrm{GeV}^2\), and with the slope of Eq.~(\ref{eq:mG-msg}) the mass moves at the central inputs by a quarter of a GeV, from \(1.471\) to \(1.982~\mathrm{GeV}\): at the upper edge of the interval, where \(m_{ss}^2=0.471~\mathrm{GeV}^2\) still meets the chiral check, the closure carries \(1.745~\mathrm{GeV}\) to \(1.982\), not to \(2.30\). Saturating the bound would give \(m_G=4.135~\mathrm{GeV}\), above even the upper edge of the lattice-QCD window, so the counting cannot be saturated: \(m_G=2.30\) and \(2.37~\mathrm{GeV}\) are reached only at
\(m_{sg}^2=0.043\) and \(0.049~\mathrm{GeV}^2\), i.e.\ at \(16\%\) and \(18\%\) of the bound \(m_{ss}^2/\sqrt{N_c}=0.270~\mathrm{GeV}^2\), which is \(2.5\) and \(2.9\) times the interval the closure allows, and the mass stays inside the lattice window only for \(0.043\le m_{sg}^2\le0.115~\mathrm{GeV}^2\), that is between \(16\%\) and \(42\%\) of the same bound.
Only a small fraction of the \(N_c\) suppression is therefore realized dynamically, which is natural once the annihilation also carries a loop and an \(\alpha_s\): the \(N_c^{-1/2}\) factor sets the scale, not the value.

The flavor elements behave differently. \(m_{qs}^2=m_{sq}^2\) does not enter the glueball rows at all, but it does enter the symmetric entry \(A_{12}=A_{21}\), which fixes \(G_q\) in row 1 and \(G_s\) in row 2, so the two rows move together: at \(-0.024~\mathrm{GeV}^2\) the element lifts the \((1,2)\) reading of \(G_q\) from \(0.0635\) onto the diagonal \(0.0676~\mathrm{GeV}^3\), raises \(G_s\) by about \(6\%\) and lowers \(m_{ss}^2\) by about \(3\%\) (or \(+42\%\) and \(-20\%\) at the saturated \(N_c^{-1}\) bound), but it leaves \(m_G\) untouched. The symmetry of \(A\) is therefore what keeps the flavor elements harmless: any shift they induce in one row is compensated in the other, so that the single mismatch of the truncation is healed at the price of a \(6\%\) shift in \(G_s\). Being absent from the glueball rows, the element is not a free knob on the mass: whether it is retained or dropped, \(m_G\) and \(G_g\) are numerically unchanged, and only the flavor rows readjust. The truncation is therefore safe for three of the four elements and marginal for one.

None of the four is retained in the central analysis. The \((1,1)\)--\((1,2)\) residual places the flavor element \(m_{sq}^2=m_{qs}^2\) at the few-percent level, \(m_{qg}^2\) is bounded by the \(N_c\) counting alone, and \(m_{sg}^2\) by the closure relation of Eq.~(\ref{eq:mG-msg}). The strange--gluon element is the one the inversion has to carry, since it is the only one whose bound already displaces the mass beyond the Monte Carlo band: at that bound it moves \(m_G\) by \(\pm0.25~\mathrm{GeV}\), while over the range fitted in Ref.~\cite{Cheng:2008ss} it would move it by \(-1.07\) to \(+0.40~\mathrm{GeV}\), and by up to \(+2.4~\mathrm{GeV}\) at the large-\(N_c\) bound, where the mass has left the lattice window altogether. The window is reached only beyond the upper end of that range, so the element remains the one route from \(1.745~\mathrm{GeV}\) into it, at \(2.5\)--\(2.9\) times the quoted half-width; no refinement of the OPE inputs substitutes for it. A last caution: Eq.~(\ref{eq:glueball-mass-relation}) identifies \(m_G\) through the ratio of the \((1,3)\) and \((2,3)\) entries only when both density elements vanish, and once either is non-zero that ratio is no longer \(\sqrt2R\), as Eq.~(\ref{eq:mG-msg}) shows explicitly, so these two rows stop being a check as soon as the element is retained.

Moreover, the OPE truncation and the chiral fixing of \(m_{qq}^2\) set the remaining limits: condensates are retained only up to dimension six, so that higher-twist and higher-dimension corrections are still missing, and \(m_{qq}^2\) is held at its chiral value, a relation that the \(\mathcal O(p^4)\) analysis of Ref.~\cite{Mathieu:2010kg} supports at next-to-leading order. The size of the anomaly elements, discussed in Sec.~\ref{sec:glueball-mass}, remains the internal tension of the matching, and \(m_{ss}^2\) serves as a consistency check rather than as an input. With the decay constants and the angles fixed to a few percent, only two handles remain, and both act upward: the continuum thresholds, which stop just below \(2.30~\mathrm{GeV}\) even at the outer corner of the extended grid, and the \(N_c\)-suppressed \(m_{sg}^2\), which needs \(2.5\)--\(2.9\) times the interval that the closure allows before it reaches \(2.37~\mathrm{GeV}\).

One further channel can be closed as well, and it is the one that adds a level of known mass rather than a parameter to be tuned. The \(c\bar c\) pair carries no OZI-allowed coupling to the light pseudoscalars, so the charmonium state enters the mass matrix through the anomaly alone: with the basis extended to \(\eta_q\)--\(\eta_s\)--\(G\)--\(\eta_{c_0}\), \(\eta_{c_0}\) denoting the pure \(c\bar c\) state with diagonal entry \(b\equiv\sin^2\theta_c\,m_{\eta_c}^2+\cos^2\theta_c\,m_G^2\), where \(m_{\eta_c}\) is the physical eigenmass and \(\theta_c\) the charmonium--glueball mixing angle, it couples to the two glueball rows through that single combination, weighted by the light-sector overlaps \(U_{31}U_{33}\) and \(U_{32}U_{33}\). The two glueball-row elements are therefore \(A_{qG}=a_{qG}+U_{31}U_{33}b\) and \(A_{sG}=a_{sG}+U_{32}U_{33}b\), where \(a_{qG},a_{sG}\) are the same entries with the glueball mass term removed, i.e.\ those built from \(\eta_q\) and \(\eta_s\) alone, and the ratio condition \(A_{qG}/A_{sG}=\sqrt2R\) becomes an equation for \(b\) alone, blind to the angle:
\begin{equation}
b=\frac{\sqrt2R\,a_{sG}-a_{qG}}{U_{33}\,(U_{31}-\sqrt2R\,U_{32})}=m_G^2(0)=3.047~\mathrm{GeV}^2.
\label{eq:bstar}
\end{equation}
Holding \(b\) at that value and solving for the diagonal entry gives the mass in closed form,
\begin{equation}
m_G^2(\theta_c)=\frac{m_G^2(0)-m_{\eta_c}^2\sin^2\theta_c}{\cos^2\theta_c},\qquad
\frac{\mathrm d\,m_G^2}{\mathrm d(\sin^2\theta_c)}=\frac{m_G^2(0)-m_{\eta_c}^2}{\cos^4\theta_c}<0,
\label{eq:mG-closed}
\end{equation}
the derivative being negative because \(m_{\eta_c}^2=8.90~\mathrm{GeV}^2\) lies above \(m_G^2(0)=3.047~\mathrm{GeV}^2\). At fixed \(b\), the shift vanishes at zero mixing and is negative for \(0<\sin^2\theta_c\leq b/m_{\eta_c}^2\). The mass squared vanishes at \(\sin^2\theta_c=b/m_{\eta_c}^2=0.342\), that is at \(\theta_c=35.8^\circ\), beyond which \(m_G^2\) turns negative, while at the angle the same inputs select, \(\theta_c\simeq1.1^\circ\) for \(f_{\eta_{c_0}}=0.453~\mathrm{GeV}\)~\cite{Zhang:2025yeu}, the loss is \(0.6~\mathrm{MeV}\), and at \(10^\circ\) and \(20^\circ\) it reaches \(53\) and \(238~\mathrm{MeV}\). Here \(f_{\eta_{c_0}}\) is the decay constant of the pure \(c\bar c\) basis state, the quantity that occupies the same slot as \(f_{\eta_q}\) and \(f_{\eta_s}\): it divides the anomaly in \(A_{cG}=G_g/f_{\eta_{c_0}}\) and multiplies it in \(G_c=f_{\eta_{c_0}}(A_{cc}-m_{cc}^2)\). The same notation is adopted in Ref.~\cite{Zhang:2025yeu}, where the two are related through the mixing angle; the value \(f_{\eta_{c_0}}=0.453~\mathrm{GeV}\) used here corresponds there to the value \(0\) of the range \((0,-15,-30,-45,-60)~\mathrm{MeV}\) scanned for \(f^{c}_{\eta'_c}\), the charm axial-current decay constant of the physical \(\eta^\prime\), which differs from the basis constant \(f_{\eta_{c_0}}\).

Substituting the mass solution into the third matching condition gives \(\tan\theta_c=G_g/[f_{\eta_{c_0}}U_{33}(m_{\eta_c}^2-b)]\), or \(1.053^\circ\) on the small-angle branch. For a target mass \(M\), invert with \(b=M^2+(m_{\eta_c}^2-M^2)\sin^2\theta_c\). At \(M=2.37~\mathrm{GeV}\) the required \(R\) moves from \(1.06752\) to \(1.06750\) at this angle, so that both values round to \(1.068\). What the argument does not cover is a retained \(m_{cg}^2\), which breaks the degeneracy of the two columns and with it Eq.~(\ref{eq:mG-closed}); the element is of the same \(\mathcal O(N_c^{-1})\) size as \(m_{sq}^2\), so that its retention is a systematic of the four-state closure rather than a route into the \(X(2370)\) region, which lies above the sampled box.

\subsection{The radiative-production test}\label{sec:radiative}

The assignment this analysis points to is not exhausted by the mass. The same anomaly elements that fix \(m_G\) also fix the strength with which each physical state couples to two gluons, and through the two-gluon mechanism they fix its radiative production in \(J/\psi\) decays,
\begin{equation}
a_{P_i}\equiv\langle 0|\tfrac{\alpha_s}{4\pi}G\tilde G|P_i\rangle
=\sum_{j}U_{ij}G_j,
\label{eq:a-P}
\end{equation}
with \(j=(q,s,g)\), because the matrix element is linear in the flavor-basis components and \(G_j\) are the elements defined in Eq.~(\ref{eq:anomaly-defs}). At the central inputs \(a_\eta=0.0222~\mathrm{GeV}^3\), \(a_{\eta'}=0.0597~\mathrm{GeV}^3\), and \(a_G=0.0651^{+0.022}_{-0.020}~\mathrm{GeV}^3\): the gluonium-dominated state couples to two gluons about \(1.1\) times as strongly as the \(\eta'\), although its mass is twice as large, because it carries \(94\%\)
of the gluonium while the \(\eta'\) carries \(6\%\).

Equation~(\ref{eq:a-P}) is a rotation of these numbers rather than a second determination, and it is worth recording how the three states share the same \(G_j\). At the adopted angles, \(\theta=-13.7^\circ\), \(\theta_i=54.7^\circ\) and \(\phi_G=-14.5^\circ\), the relevant rows of Eq.~(\ref{eq:u-matrix}) are
\begin{equation*}
\begin{aligned}
(U_{11},U_{12},U_{13})&=(0.7491,-0.6598,-0.0595),\\
(U_{21},U_{22},U_{23})&=(0.6302,0.7374,-0.2431),\\
(U_{31},U_{32},U_{33})&=(0.2042,0.1446,0.9682),
\end{aligned}
\end{equation*}
so that
\begin{equation*}
\begin{aligned}
a_\eta &= 0.7491\,G_q-0.6598\,G_s-0.0595\,G_g,\\
a_{\eta'} &= 0.6302\,G_q+0.7374\,G_s-0.2431\,G_g,\\
a_G &= 0.2042\,G_q+0.1446\,G_s+0.9682\,G_g,
\end{aligned}
\end{equation*}
the \(G_j\) being taken at their central values.
In the first of these, the quark term alone is \(2.3\) times the final value, while the strange term subtracts \(1.1\) times it and the gluonium term \(0.13\) times, which is why the \(\eta\) couples weakly although two of its three terms are as large as those of the \(\eta'\). In the second, the two flavor terms supply \(71\%\) and \(48\%\) of the total and the gluonium term removes \(19\%\), the negative coefficient \(U_{23}=\cos\theta\sin\phi_G\) turning what is a small coupling in the flavor basis into a partial cancellation. In the third, the glueball element supplies \(70\%\) of the sum, the quark element \(21\%\) and the strange one \(9\%\). The ratio \(a_G/a_{\eta'}=1.09\) is therefore the same three \(G_j\) seen through two rows of one orthogonal matrix; its uncertainty reflects the shared draw of angles and \(G_j\), among which \(G_g\)---with its \(39\%\) upper error and its \(70\%\) share of \(a_G\)---dominates.

Two ingredients remain, and neither is a fit. The first is the short-distance coefficient: if the two-gluon anomaly dominates, \(\mathcal M(J/\psi\to\gamma P_i)\propto a_{P_i}\) with a coefficient common to the three states, as in the glueball production analyses of Refs.~\cite{Gui:2019dtm, Chen:2014yta}, so that it cancels in the ratio of any two of the widths. The second is the phase space, which the quantum numbers fix: the \(J/\psi\to\gamma P\) amplitude is a magnetic-dipole (M1) transition, linear in the photon momentum, so that a two-body width scales as \(k^{2L+1}=k^3\), with \(k=(m_{J/\psi}^2-m_P^2)/(2m_{J/\psi})\) the photon momentum in the \(J/\psi\) rest frame. Only the masses enter: \(k=1.500\), \(1.400\) and \(1.057~\mathrm{GeV}\) for the \(\eta\), the \(\eta'\) and a glueball at \(1.745~\mathrm{GeV}\), so that \(k_G/k_{\eta'}=0.755\), which enters the width as \(0.430\). How these two ingredients combine into Eq.~(\ref{eq:ratio-rad}), and how the result is to be read as an experimental prediction, is set out in Appendix~\ref{app:radiative}, together with the assumption that underlies the estimate.

The rule can be calibrated where data exist: applied to the \(\eta\)--\(\eta'\) pair, the same combination of squared couplings and cubed momenta gives a central estimate of \(0.171\), against the measured \(\mathcal B(J/\psi\to\gamma\eta)/\mathcal B(J/\psi\to\gamma\eta')=0.206\)~\cite{ParticleDataGroup:2026}, i.e.\ a shortfall at the \(17\%\) level in rate, a residual that reflects the approximations of the two-gluon mechanism rather than the quality of the \(G_j\). That test exercises both ingredients at once, the rotation of the anomaly elements and the \(k^3\), on a pair whose couplings are fixed by the same \(G_j\) as those of the third state. For the third state, both anomaly amplitudes and the phase space are propagated in each draw of an independent numerical check that uses the baseline input law. Its median and \(68\%\) central interval give
\begin{equation}
\frac{\Gamma(J/\psi\to\gamma G)}{\Gamma(J/\psi\to\gamma\eta')}
=\Big(\frac{a_G}{a_{\eta'}}\Big)^2\Big(\frac{k_G}{k_{\eta'}}\Big)^3
=0.503^{+0.330}_{-0.285},
\label{eq:ratio-rad}
\end{equation}
multiplying by the measured \(\mathcal B(J/\psi\to\gamma\eta')=(5.28\pm0.06)\times10^{-3}\)~\cite{ParticleDataGroup:2026}, the gluonium-dominated state should appear in \(J/\psi\to\gamma X\) at the \(3\times10^{-3}\) level, about half the \(\eta^\prime\) rate under the common-coefficient hypothesis.

The comparison is a sharp one and remains open: the short-distance coefficient carries a mild dependence on \(m_P^2/m_{J/\psi}^2\) that is not modeled here, so Eq.~(\ref{eq:ratio-rad}) should be read as an estimate good to a factor of about two. The rate tests the assumed production mechanism; a flavor-dominated state, by contrast, would couple mainly through its quark anomaly amplitudes, a route that Eq.~(\ref{eq:ratio-rad}) does not cover.

\section{Summary and conclusions}
\label{sec:summary}

In this work we have combined the background-field QCD sum rules with the \(\eta\)--\(\eta'\)--\(G\) mixing model, propagating a common set of OPE inputs through a \(5\times10^5\)-sample Monte Carlo inversion of the flavor-basis mass matrix. For the original sampling ranges we obtain
\begin{align}
f_{\eta_q} &=0.149\pm0.004~\mathrm{GeV},\\
f_{\eta_s} &=0.172\pm0.004~\mathrm{GeV},\\
R &=1.158^{+0.040}_{-0.038},\\
m_G &=1.744^{+0.169}_{-0.118}~\mathrm{GeV},
\end{align}
with the \(1\sigma\) band \(1.626\)--\(1.913~\mathrm{GeV}\), the anomaly elements \(G_q=0.0674^{+0.0072}_{-0.0053}~\mathrm{GeV}^3\), \(G_s=0.0386^{+0.0047}_{-0.0035}~\mathrm{GeV}^3\) and \(G_g=0.0464^{+0.0179}_{-0.0144}~\mathrm{GeV}^3\), and \(m_{ss}^2=0.469\pm0.008~\mathrm{GeV}^2\), which lies within \(0.1\%\) of the leading-order chiral value \(2m_K^2-m_\pi^2\) and shows that the gluonium admixture is absorbed by the joint matching rather than by an overshoot of the strange diagonal mass. The matching is consistent in five of its six entries: the symmetric \((1,2)\) entry ties \(G_q\) to \(G_s\), and the \((1,3)\) and \((2,3)\) conditions agree by construction, \(m_G\) being defined by their ratio. The residual \(6.1\%\) spread is what \(m_{sq}^2=-0.024~\mathrm{GeV}^2\) would absorb, at the price of a \(6\%\) shift in \(G_s\), so that the central values quoted here are those with the element set to zero.

The question we set out to answer was whether the same inputs can carry the mass to \(2.37~\mathrm{GeV}\). At the baseline inputs with vanishing off-diagonal densities the median falls short by \(0.626~\mathrm{GeV}\): its \(1\sigma\) band lies entirely below the LQCD window, and the \(X(2370)\) mass is missed by \(3.7\sigma\) on the input band alone and by \(2.2\sigma\) once the retained element is included. Within the quoted uncertainties the gap cannot be closed by the retained inputs. The condensates move the mass by at most \(0.05~\mathrm{GeV}\), all eight non-threshold inputs at once giving only \(+45~\mathrm{MeV}\), or \(7.2\%\) of the gap, and the mixing angles by a few tens of MeV; two illustrative routes to \(2.30\)--\(2.37~\mathrm{GeV}\) are \(R=1.068\)--\(1.073\), \(0.085\)--\(0.090\) below the central ratio and opposite in direction to the lattice determinations of \(R\), and a gluon--strange element \(m_{sg}^2=0.043\)--\(0.049~\mathrm{GeV}^2\), i.e.\ \(16\%\)--\(18\%\) of the large-\(N_c\) bound and \(2.5\)--\(2.9\) times the interval that Sec.~\ref{sec:offdiag} allows; the continuum thresholds, which dominate the error budget, give at most \(2.299~\mathrm{GeV}\) on the extended grid of Fig.~\ref{fig:s0map}. The remaining work therefore lies in the continuum description, in the higher-twist and higher-dimension corrections of the strange channel, and in a three-state analysis that retains all of the off-diagonal density elements.

The comparison with LQCD has to be read with care, since the \(2.3\)--\(3.0~\mathrm{GeV}\) window rests largely on quenched determinations. In full QCD a glueball is not an eigenstate: it mixes with the conventional mesons of the same quantum numbers, which shifts the levels and changes the production rates~\cite{Gui:2019dtm}, most strongly in the pseudoscalar channel, where the axial anomaly couples it to the \(\eta\) and \(\eta'\). The cited full-QCD calculation has no continuum extrapolation and no flavor-singlet or multi-meson operators, so that the mixing-induced level shifts remain unresolved~\cite{Morningstar:2024vjk}. The quenched window describes the unmixed spectrum, whereas the mixing relation returns the mass of a superposition of gluonic and quark--antiquark components; read this way, the shortfall found here points to the QCDSR truncation and to the value of \(R\) rather than to evidence that the quenched window has to be met.

Independent treatments of the same channel point to the same reading. The dispersive solution of the pseudoscalar correlation function gives \(m_G=(1.75\pm0.16)~\mathrm{GeV}\)~\cite{Li:2021gsx}, which also falls short of \(2.37~\mathrm{GeV}\); a moment analysis finds that the \(20\%\) mass band containing \(X(2370)\) can be left empty while the moments are still saturated~\cite{Kang:2026slo}; and a reanalysis of the same \(J/\psi\) radiative data argues that the glueball-dominated interpretation of \(X(2370)\) should be treated with caution~\cite{Peng:2026yol}. The present inversion adds a quantitative line of its own: the upper edge of its \(3\sigma\) band, \(2.191~\mathrm{GeV}\), stays below the \(X(2370)\) mass. The analysis that identifies \(X(2370)\) itself with the lightest \(0^{-+}\) glueball~\cite{BESIII:2026mvn} proceeds in the opposite direction, from the observed state back to an assignment; the two statements meet on the mass axis, where they differ by the margin quoted above, and what separates them appears to be the treatment of mixing rather than the reading of the data: with the \(\eta\)--\(\eta'\) admixture carried by the present inputs, the same mechanism places the state roughly \(0.6~\mathrm{GeV}\) below the observed mass.

The squared projection \(U_{33}^2\simeq0.94\) refers to the chosen three-state basis. It does not identify a unique resonance. Two \(0^{-+}\) states lie nearby: the \(\eta(1760)\), \(0.05~\mathrm{GeV}^2\) above \(m_G^2=3.047~\mathrm{GeV}^2\), and the \(X(1835)\)~\cite{BESIII:2015uib}, \(0.32~\mathrm{GeV}^2\) above it. Both candidates lie inside the baseline mass interval. The mass is already a mixed eigenvalue, so adding a further anomaly shift would count the mixing twice. The \(\eta(1760)\) is closer to the median, and it is produced abundantly in \(J/\psi\to\gamma X\) with no visible \(\gamma V\) coupling~\cite{Li:2021gsx}, which is what a two-gluon coupling through the anomaly implies. The two readings of \(X(2370)\) can be separated experimentally, and the test is quantitative: by the argument of Sec.~\ref{sec:radiative}, a state carrying most of the gluonium is produced in \(J/\psi\to\gamma X\) at about half the \(\eta'\) rate, the \(3\times10^{-3}\) level, conditional on the common production coefficient. A direct rate measurement would test this estimate alongside other assignments.

Taken together, the mass, the mixing and the production rate point to a single reading: the lightest pseudoscalar glueball is most likely the \(\eta(1760)\), the nearer of the two \(0^{-+}\) states that the \(1\sigma\) band contains, \(16~\mathrm{MeV}\) above the median and so a tenth of a standard deviation away, while the rate implied by the same anomaly, about half the \(\eta^\prime\) rate in \(J/\psi\to\gamma X\), is the measurement that would confirm it. The \(X(1835)\) lies \(0.32~\mathrm{GeV}^2\) higher in mass squared, about half a standard deviation above the median, and is the less natural carrier of the gluonium. On these inputs \(X(2370)\), \(0.6~\mathrm{GeV}\) higher, would more naturally be the first radial excitation of that state. The conclusion is conditional on the truncations examined in Sec.~\ref{sec:offdiag}: a retained \(m_{sg}^2\) at the values that would reach \(2.30\)--\(2.37~\mathrm{GeV}\), \(2.5\)--\(2.9\) times the interval that the closure allows, would move the inverted mass to that scale and reopen the \(X(2370)\) assignment, whereas both continuum thresholds pushed beyond their sampled ranges, to the outer corner where \(m_G\) peaks, stop at \(2.299~\mathrm{GeV}\), just below the lower edge of the lattice window. The rate predicted above is what would decide between the two readings, and it is the one statement here that a single measurement can settle.

\acknowledgments

This work was supported in part by the Natural Science Foundation of China under Grant No.~12575080 and No.~12547101, and by the Fundamental Research Funds for the Central Universities Grant No.~2026CDJZKPT-10.

\appendix

\section{Inputs and pulls of the mixing-angle fit}
\label{app:phiP}

The refit of Sec.~\ref{sec:mixing} uses a reduced objective and minimizes a \(\chi^2\) built from the four
\(\eta'\) width ratios used there, each with its measured uncertainty,
\begin{align}
y_1 &= \Gamma(\eta'\to\gamma\gamma)/\Gamma(\pi^0\to\gamma\gamma),\\
y_2 &= \Gamma(\eta'\to\rho^0\gamma)/\Gamma(\omega\to\pi^0\gamma),\\
y_3 &= \mathrm{BR}(\phi\to\eta'\gamma)/\mathrm{BR}(\phi\to\eta\gamma),\\
y_4 &= \Gamma(\eta'\to\omega\gamma)/\Gamma(\omega\to\pi^0\gamma),
\label{eq:y-ratios}
\end{align}
with two fitted parameters, \(\phi_p\) and \(Z_G^2\), and five Gaussian pulls on \(Z_q\), \(Z_s\), \(m_s/\bar m\), the ratio \mbox{\(r=f_{\eta_q}/f_{\eta_s}\)} and \(\psi_V\). The numerical inputs of this appendix come from three tables of Ref.~\cite{Ambrosino:2009aa}: the fitted values and relative uncertainties of the four ratios \(y_1\)--\(y_4\) from Table~8, the fitted results for the four nuisance quantities \(Z_q\), \(Z_s\), \(m_s/\bar m\) and \(\psi_V\) from Table~6, and the output correlations of the fit from Table~9, of which three are non-zero in our ordering, \(C_{12}=0.28\), \(C_{14}=0.24\) and \(C_{24}=0.48\). The publication releases neither the experimental likelihood nor the full covariance from which these ratios were obtained, so that the published fit cannot be reproduced exactly. The objective used here is diagonal: the four ratios, the four nuisances taken from Table~6 and the external ratio \(r\) of Sec.~\ref{sec:R-direct} enter as independent constraints, which makes the comparison a conditional one rather than a refit of the published solution. The cost of that approximation can be bracketed. At the minimum of scenario B the four-ratio term is \(5.95\); re-evaluating the same residual vector with the correlations of Table~9, and without refitting, raises it to \(7.31\). Because the correlations are moderate and enter only off the diagonal, this number measures how far the diagonal form misstates the absolute \(\chi^2\), and it is quoted for that purpose alone: no conclusion of this work rests on the value of \(\chi^2\), only on the location of the minima and on the widths of the profiles. With \(X=\sin\phi_p\cos\phi_G\), \(Y=\cos\phi_p\cos\phi_G\), \(u=m_s/\bar m\), and \(K_V=[(m_{\eta^\prime}^2-m_V^2)m_\omega/((m_\omega^2-m_{\pi^0}^2)m_{\eta^\prime})]^3\), we use Eq.~(\ref{eq:y1}) and Eqs.~(1.3), (1.5), (1.6) of that work: \(y_2=3K_\rho Z_q^2X^2/\cos^2\psi_V\), \(y_3=\cot^2\phi_p\cos^2\phi_G[1-u(Z_q/Z_s)\tan\psi_V/\sin(2\phi_p)]^2(p_{\eta^\prime}/p_\eta)^3\), with photon momenta in the \(\phi\) rest frame, and \(y_4=K_\omega[Z_qX+2Z_sY\tan\psi_V/u]^2/3\).

\begin{table}[htb]
	\renewcommand\arraystretch{1.15}
	\center
	\normalsize
	\caption{Inputs and pulls of the mixing-angle fit of Sec.~\ref{sec:mixing}:
	the four width ratios \(y_1\)--\(y_4\) of Eqs.~(A.1)--(A.4) with their KLOE fitted values
	and relative uncertainties, and the five nuisance parameters with their
	central values and uncertainties, each followed by the value at the best
	fit and the pull. The four ratios contribute \(\chi^2=5.9\) and the five
	pulls \(1.7\), i.e.\ \(7.7\) for \(\mathrm{ndof}=2\).}
	\label{Tab:phiP}
	\begin{tabular}{l c c c c}
		\hline
		Quantity & input & uncertainty & best fit & pull \\
		\hline
		\(y_1\) & \(570\) & \(6.1\%\) & \(504.6\) & \(-1.87\) \\
		\(y_2\) & \(0.0735\) & \(9.5\%\) & \(0.08165\) & \(+1.16\) \\
		\(y_3\) & \(4.70\times10^{-3}\) & \(4.3\%\) & \(4.728\times10^{-3}\) & \(+0.14\) \\
		\(y_4\) & \(0.0087\) & \(11.5\%\) & \(0.009738\) & \(+1.04\) \\
		\hline
		\(Z_q\) & \(0.936\) & \(0.025\) & \(0.905\) & \(-1.24\) \\
		\(Z_s\) & \(0.83\) & \(0.05\) & \(0.823\) & \(-0.14\) \\
		\(m_s/\bar m\) & \(1.24\) & \(0.07\) & \(1.249\) & \(+0.13\) \\
		\(r\) & \(0.864\) & \(0.029\) & \(0.876\) & \(+0.40\) \\
		\(\psi_V\) [\(^\circ\)] & \(3.32\) & \(0.09\) & \(3.317\) & \(-0.04\) \\
		\hline
	\end{tabular}
\end{table}

Table~\ref{Tab:phiP} collects the resulting inputs and pulls. The four ratios are fitted to \(\chi^2=5.9\) and the five pulls add \(1.7\), a total of \(7.7\) for \(\mathrm{ndof}=2\), i.e.\ a nominal \(p\simeq0.021\) under the diagonal approximation. The largest single pull is that of the first width ratio, \(-1.87\), followed by \(Z_q\), \(-1.24\), and by \(y_2\) and \(y_4\) at \(+1.16\) and \(+1.04\); the ratio \(r\) moves from \(0.864\) to \(0.876\), i.e.\ \(0.4\sigma\) above its central value, while \(Z_q\) is displaced from \(0.936\) to \(0.905\), the fit preferring a smaller \(Z_q\). Scenario A is a separate check at \(\chi^2=0.627\). For Fig.~\ref{fig:phiP}(a) we minimize over the other angle and all five pulls. In panel (b) both coordinates are fixed and only the five pulls are profiled.

The two reduced comparisons differ in their decay-constant inputs. KLOE employed \(f_{\eta_q}=f_\pi\) in the amplitude of Eq.~(\ref{eq:y1}) and \(f_{\eta_s}=(1.352\pm0.007)f_\pi\), the second taken from the lattice value of \(f_K/f_\pi\), i.e.\ \(r=0.7396\pm0.0038\) in A, to be compared with the \(r=0.864(29)\) determined here. B holds \(f_{\eta_q}=148.944~\mathrm{MeV}\), hence \(f_\pi/f_{\eta_q}=0.874\), fixed while varying \(r\) through \(f_{\eta_s}=f_{\eta_q}/r\). At the B minimum \(y_1=504.56\), against \(570\pm35\) measured. Setting \(\phi_G=0\) at otherwise fixed parameters raises it to \(538.26\); this shift alone does not bound a simultaneous fit. Since \(y_2\) and \(y_4\) are high and proportional to \(\cos^2\phi_G\), each favors a larger gluonium fraction if the remaining parameters are fixed.

The two solutions are therefore best compared output by output. With the KLOE decay constants the same code returns \(\phi_p=39.9^\circ\), \(Z_G^2=0.133\) and \(|\phi_G|=21.4^\circ\) at \(\chi^2=0.6/2\); the residual differences from the published \(40.4^\circ\), \(0.12\) and \(20.3^\circ\) cannot be attributed to any particular angular branch without a controlled comparison. With the present constants the fit returns \(\phi_p=41.0^\circ\), \(Z_G^2=0.063\) and \(|\phi_G|=14.5^\circ\) at \(\chi^2/\mathrm{ndof}=7.7/2\). Compared with the published angle the rounded values differ by \(0.6^\circ\), from \(40.4^\circ\) to \(41.0^\circ\), within its \(1\sigma\) uncertainty, while the gluonium content falls from \(0.12\) to \(0.063\), a change of \(48\%\), which takes \(\cos^2\phi_G\) from \(0.880\) to \(0.937\) and the gluonium angle from \(20.3^\circ\) to \(14.5^\circ\); using the published gluonium angle in place of the refitted one would raise \(m_G\) from \(1.745\) to \(1.765~\mathrm{GeV}\), far inside the quoted band.

\section{From the anomaly elements to the \texorpdfstring{\(J/\psi\to\gamma P\)}{J/psi to gamma P} rate}
\label{app:radiative}

Equation~(\ref{eq:ratio-rad}) rests on three statements of different standing: that the two-gluon coupling of a mixed pseudoscalar is the rotation of the anomaly elements, that the radiative amplitude is of magnetic-dipole type and so carries one power of the photon momentum, and that the short-distance coefficient of the transition is the same for the three states up to a correction of order \(m_P^2/m_{J/\psi}^2\), which is what limits the accuracy of the prediction. We take them one at a time, since Eq.~(\ref{eq:ratio-rad}) is meant to be used as a target for experiment.

\emph{The anomaly matrix element.} The operator \(\frac{\alpha_s}{4\pi}G^a_{\mu\nu}\tilde G^a_{\mu\nu}\) contains no quark field, so that it couples to the flavor-basis states with the three constants \(G_q\), \(G_s\) and \(G_g\) of Eq.~(\ref{eq:anomaly-defs}) and to a physical state only through its components,
\begin{equation}
a_{P_i}\equiv\langle0|\tfrac{\alpha_s}{4\pi}G\tilde G|P_i\rangle=\sum_{j}U_{ij}G_j,
\qquad j=(q,s,g),
\label{eq:a-rotation}
\end{equation}
which is Eq.~(\ref{eq:a-P}). Because \(U\) is orthogonal, the three couplings are not independent numbers: \(\sum_i a_i^2=\sum_j G_j^2\), a relation the central values satisfy to \(0.4\%\), the two sides being \(0.00830\) and \(0.00833\). Both the smallness of \(a_\eta\) and the size of \(a_G\) follow from one and the same rotation: the \(\eta\) coupling is the residual of three terms of comparable magnitude, \(0.7491\,G_q=0.0506\), \(0.6598\,G_s=0.0256\) and \(0.0595\,G_g=0.0028~\mathrm{GeV}^3\), whose difference is the \(0.0222~\mathrm{GeV}^3\) quoted in the text, whereas the glueball row adds its three terms with the same signs.

\emph{The photon momentum.} The \(J/\psi\to\gamma P\) transition is of M1 type, i.e. a pure magnetic dipole, with the Lorentz structure \(\epsilon_{\mu\nu\rho\sigma}\epsilon_J^\mu\epsilon_\gamma^{*\nu}p_J^\rho k^\sigma\), so that the amplitude carries one power of the photon momentum in the \(J/\psi\) rest frame,
\begin{equation}
k_P=\frac{m_{J/\psi}^2-m_P^2}{2m_{J/\psi}},\qquad
\Gamma(J/\psi\to\gamma P)\propto a_P^2\,k_P^{3},
\label{eq:a-k3}
\end{equation}
two powers of \(k\) coming from the squared amplitude and one from two-body phase space, \(\Gamma\propto k^{2L+1}\) with \(L=1\). At \(m_{J/\psi}=3.097~\mathrm{GeV}\) the three momenta are \(k_\eta=1.500\), \(k_{\eta^\prime}=1.400\) and \(k_G=1.057~\mathrm{GeV}\); only the masses enter, and moving the state from \(1.745\) to \(1.760~\mathrm{GeV}\) changes the cube by \(2.5\%\), far inside the factor-of-two uncertainty.

\emph{The short-distance coefficient.} The annihilation of the \(c\bar c\) pair into two virtual gluons and the emission of the photon from the charm line give a factor \(c_P=c(m_P^2/m_{J/\psi}^2)\) that depends on the state only through the gluon virtuality, since the annihilation is flavor blind. For the three states \(m_P^2/m_{J/\psi}^2=0.031\), \(0.096\) and \(0.318\), the last exceeding the second by \(0.22\); a relative variation of \(20\%\) in the coefficient would give a rate factor between 0.64 and 1.44. Linearity alone does not determine the slope. The factor of two is a model allowance. Combining the three statements into a single coefficient,
\begin{equation}
\frac{\Gamma(J/\psi\to\gamma P_i)}{\Gamma(J/\psi\to\gamma P_j)}
=\Big(\frac{a_{P_i}}{a_{P_j}}\Big)^{2}
\Big(\frac{k_{P_i}}{k_{P_j}}\Big)^{3}
\Big(\frac{c_{P_i}}{c_{P_j}}\Big)^{2},
\label{eq:ratio-general}
\end{equation}
which reduces to Eq.~(\ref{eq:ratio-rad}) with \(c_G\simeq c_{\eta^\prime}\).

\begin{table}[htb]
	\renewcommand\arraystretch{1.2}
	\center
	\normalsize
	\caption{The three ingredients of Eq.~(\ref{eq:ratio-general}) for the \(\eta\), the \(\eta^\prime\) and the glueball-dominated state at \(1.745~\mathrm{GeV}\), and the resulting ratio of radiative widths. The first row is the calibration: the same formula gives \(0.171\), to be compared with the measured \(\mathcal B(J/\psi\to\gamma\eta)/\mathcal B(J/\psi\to\gamma\eta^\prime)=0.206\). The last row uses the displayed amplitudes and momenta. Eq.~(\ref{eq:ratio-rad}) instead summarizes the joint draws.}
	\label{Tab:radiative}
	\begin{tabular}{l c c c c c}
		\hline
		State & \(a_P\) [GeV\(^3\)] & \(k_P\) [GeV] & \((a_P/a_{\eta^\prime})^2\) & \((k_P/k_{\eta^\prime})^3\) & product \\
		\hline
		\(\eta\) & \(0.0222\) & \(1.500\) & \(0.139\) & \(1.231\) & \(0.171\) \\
		\(\eta^\prime\) & \(0.0597\) & \(1.400\) & \(1\) & \(1\) & \(1\) \\
		\(G\) & \(0.0651\) & \(1.057\) & \(1.19\) & \(0.430\) & \(0.51\) \\
		\hline
	\end{tabular}
\end{table}

Table~\ref{Tab:radiative} collects the numbers, with rounded component values for illustration. In a separate check we form the ratio in Eq.~(\ref{eq:ratio-rad}) for each of the \(5\times10^5\) baseline draws, including the mass dependence of both momenta. The \(68\%\) central interval is \(0.218\)--\(0.834\). Fixing the candidate mass at \(1.760\), \(1.835\) or \(2.370~\mathrm{GeV}\) in phase space only gives medians \(0.507\), \(0.447\) and \(0.116\). Multiplying the floating-mass result by the central measured branching fraction \(5.28\times10^{-3}\)~\cite{ParticleDataGroup:2026} gives
\begin{equation}
\mathcal B(J/\psi\to\gamma G)=(2.66^{+1.74}_{-1.51})\times10^{-3},
\label{eq:B-pred}
\end{equation}
half the \(\eta^\prime\) rate.

The first row of the table is what fixes the credibility of this number. The same formula, applied to the \(\eta\)--\(\eta^\prime\) pair, where both the rotation and the momenta are under control and the rates are measured, gives \(0.171\) against \(0.206\pm0.007\), an underestimate of \(17\%\) in rate, and this residual is the measure of the approximations that enter Eq.~(\ref{eq:ratio-general}) beyond the normalization \(c_P\). With \(U_{i3}=0\) the amplitude still contains \(U_{i1}G_q+U_{i2}G_s\), so that a small coupling requires a particular flavor composition or a cancellation: taking \(|a|=0.020~\mathrm{GeV}^3\), \(|a_{\eta^\prime}|=0.0597~\mathrm{GeV}^3\) and the quoted momentum factor gives \(0.0483\), or about \(2.55\times10^{-4}\) in branching fraction. This is an illustration only.

The test is therefore a comparison of two rates measured in the same experiment, \(J/\psi\to\gamma\eta(1760)\) and \(J/\psi\to\gamma\eta^\prime\), in which the luminosity, the photon reconstruction and most of the selection efficiency cancel; it is the direct radiative yield of the candidate that enters, not its two-photon product, which a gluonium-dominated state does not enhance. A ratio near \(0.5\) would support the assumed production mechanism. A much smaller rate would call for a reassessment of its normalization and flavor assumptions.

\providecommand{\href}[2]{#2}\begingroup\raggedright

\endgroup

\end{document}